\documentclass[apj,twocolumn]{openjournal}
\usepackage{amsmath}
\usepackage{graphicx}
\usepackage{amssymb}
\usepackage{url}
\usepackage{xcolor}

\begin{document}

\title{J-PAS Archaeology with narrow-band photometry: the photometric sensitivity to elemental abundances in stars}

\author{P. R. T. Coelho$^{1,*}$}
\author{A. Ederoclite$^{2}$}
\author{P. Cruz$^{3}$}
\author{C. López-Sanjuan$^{2}$}
\author{V. M. Placco$^{4}$}
\author{F. Jim\'enez-Esteban$^{3}$}
\author{H. Yuan$^{7}$}
\author{A. L. Chies-Santos$^{5}$}
\author{S. Daflon$^{6}$}
\author{E. Machado-Pereira$^{2,5}$}
\author{T. A. Pacheco$^{5}$}
\author{G. M. Nascimento$^{1}$}
\author{B. Anguiano$^{2}$}
\author{A. del Pino$^{13}$}
\author{J.~A. Alzate-Trujillo$^{13}$}
\author{D. R. Gon\c{c}alves$^{8}$}
\author{L.~A. D\'iaz-Garc\'ia$^{13}$}
\author{I. Breda $^{18}$}
\author{R. Abramo$^{9}$}
\author{J. Alcaniz$^{6}$}
\author{N. Benitez$^{10}$}
\author{S. Bonoli$^{2,11}$}
\author{S. Carneiro$^{6}$}
\author{J. Cenarro$^{2,12}$}
\author{D. Crist\'obal-Hornillos$^{2}$}
\author{R. Dupke$^{6}$}
\author{R. Gonz\'alez Delgado$^{13}$}
\author{A. Hern\'an-Caballero$^{2,12}$}
\author{C. Hern\'andez-Monteagudo$^{14,15}$}
\author{J. Liu$^{16}$}
\author{A. Mar\'in-Franch$^{2,12}$}
\author{C. Mendes de Oliveira$^{1}$}
\author{M. Moles$^{2}$}
\author{F. Roig$^{6}$}
\author{L. Sodr\'e Jr.$^{1}$}
\author{K. Taylor$^{17}$}
\author{J. Varela$^{2,12}$}
\author{H. V\'azquez Rami\'o$^{2,12}$}
\author{J. Vilchez$^{13}$}
\author{J. Zaragoza-Cardiel$^{2,12}$}

\thanks{$^*$E-mail:pcoelho@usp.br}

\affiliation{$^{1}$ Universidade de São Paulo, Instituto de Astronomia, Geofísica e Ciências Atmosféricas, Rua do Matão, 1226, São Paulo, SP 05508-090, Brazil}
\affiliation{$^{2}$ Centro de Estudios de Física del Cosmos de Aragón, Plaza San Juan 1, Planta 2, 44001 Teruel, Spain}
\affiliation{$^{3}$ Centro de Astrobiología (CAB), CSIC-INTA, Camino Bajo del Castillo s/n, 28692 Villanueva de la Cañada, Madrid, Spain}
\affiliation{$^{4}$ NSF NOIRLab, Community Science and Data Center, Tucson, AZ, USA}
\affiliation{$^{5}$ Universidade Federal do Rio Grande do Sul, Porto Alegre, RS, Brazil}
\affiliation{$^{6}$ Observatório Nacional, Rio de Janeiro, RJ, Brazil}
\affiliation{$^{7}$ Beijing Normal University, 19 Xinjiekouwai Street, Haidian District, Beijing 100875, China}
\affiliation{$^{8}$ Observatório do Valongo, Universidade Federal do Rio de Janeiro, Ladeira do Pedro Antônio, 43, 20080-090 Rio de Janeiro, Brazil}
\affiliation{$^{9}$ Instituto de Física, Universidade de São Paulo, Rua do Matão, 1371, São Paulo, SP 05508-090, Brazil}
\affiliation{$^{10}$ Independent Researcher}
\affiliation{$^{11}$ Donostia International Physics Center (DIPC), Manuel Lardizabal Ibilbidea, 4, San Sebastián, Spain}
\affiliation{$^{12}$ Unidad Asociada CEFCA-IAA, CEFCA, Unidad Asociada al CSIC por el IAA y el IFCA, Plaza San Juan 1, 44001 Teruel, Spain}
\affiliation{$^{13}$ Instituto de Astrofísica de Andalucía -- CSIC, Apdo 3004, E-18080, Granada, Spain}
\affiliation{$^{14}$ Instituto de Astrofísica de Canarias, C/ Vía Láctea, s/n, E-38205, La Laguna, Tenerife, Spain}
\affiliation{$^{15}$ Universidad de La Laguna, Avda Francisco Sánchez, E-38206, San Cristóbal de La Laguna, Tenerife, Spain}
\affiliation{$^{16}$ National Astronomical Observatory of China, Chinese Academy of Sciences, Beijing, China}
\affiliation{$^{17}$ Instruments4, 4121 Pembury Place, La Canada Flintridge, CA 91011, U.S.A.}
\affiliation{$^{18}$Instituto de Astrof\'{i}sica e Ci\^{e}ncias do Espaço - Centro de Astrof\'isica da Universidade do Porto, Rua das Estrelas, 4150-762 Porto, Portugal}

\begin{abstract}
Archaeological studies exploit measurements of chemical abundances to infer the past evolution of galaxies, including our own.
To date, most of these studies have been performed with spectroscopic observations. 
Yet, the \emph{Javalambre Physics of the Accelerating Universe Astrophysical Survey} (J-PAS) filter collection provides spectral energy distributions that function as low-resolution spectra at photometric efficiency for a large number of galactic and extragalactic objects. 
To what extent can this filter system encode the signal of photospheric chemical abundances? 
This is the first paper in a series that aims to exploit J-PAS narrowband filters for stellar populations studies.
We present a grid of 4\,268 synthetic stellar spectra computed with ATLAS12 and SYNTHE, spanning effective temperatures $T_\mathrm{eff} = 4\,000 - 50\,000\,\mathrm{K}$, surface gravities $\log g = +0.5$ to $+4.5$ dex and iron abundances [Fe/H] $= -4.0$ to $+0.25$ dex, in which the abundances of helium, carbon, nitrogen, oxygen, sodium, magnesium, and calcium are varied independently. 
We use the grid as a forward model to ask which J-PAS filters respond to which elements, and by how much.
The model predictions establish clear detectability tiers of chemical elements: 
carbon and calcium show robust photometric signatures ($\Delta m_{\mathrm{AB}} \geq 0.1$) across most evolutionary phases; 
nitrogen, oxygen, and magnesium are detectable in red evolved stars; 
sodium and helium remain below the detectability threshold. These trends agree qualitatively with previous studies in other photometric systems. 
Chemical signals are concentrated in the bluest J-PAS filters, creating degeneracies that will be relevant to future inference studies. 
By varying each element independently, the grid shows which chemical information is encoded in J-PAS photometry, enabling future applications to chemically diverse populations, including carbon-enhanced metal-poor stars and accreted halo stars with non-solar-neighborhood abundance patterns.
The spectral grid is made publicly available, tabulated in 1\,\AA\ steps, so it can be used for other photometric systems.
\end{abstract}

\maketitle

\section{Introduction}\label{introduction}

In galactic archaeology, we infer the evolutionary history of
stellar systems -- stellar clusters and galaxies -- using as a fossil
record their present-day chemical abundances. In the Galaxy and nearby
systems such as the Magellanic Clouds and local group galaxies, the chemical abundances can be
measured with stellar spectroscopy, ideally with high spectral resolution. The
abundances (and kinematics) can then be compared with predictions from
chemical evolution models to infer the past evolution of these systems
\citep[e.g.,][]{barbuy+18a, chiappini23}.

When the stars of a stellar system cannot be spatially resolved, we have
to resort to measuring chemistry in the integrated light. This can be
achieved via the comparison of the observations to integrated light
stellar population models \citep[e.g.,][]{cbc20, verro+22}. This case
applies to the vast majority of the data in the Universe -- even as 
the angular resolution of our instruments increases over time, a larger 
volume of more distant and fainter galaxies will remain. 

Measurements of the chemical abundances have been
preferably performed with spectroscopy, due to its ability to de-blend individual absorption lines. The drawback is that
spectroscopy is considerably more expensive than photometry, limiting the number of objects observed for a given telescope time.

A well-known example of studying the chemistry of stellar systems with
photometry alone is the campaign of looking at multiple
stellar populations in globular clusters (GC), from the ground and from space \citep[e.g.][]{dantona+05, piotto+07, milone+12, monelli+13}, including the Hubble Space Telescope UV Legacy Survey
\citep{piotto+15}. A convenient choice of colors can be used
to arrange the stars in different groups according to their chemical
composition. The use of these so-called chromosome maps has allowed for
detailed analysis of the different generations of stars hosted by the GCs \citep{milone+18}, and the approach has been extended to further elements \citep{milone+20} and to other facilities: Gaia low-resolution spectra \citep{cordoni+23, mehta+25}, JWST \citep{salaris+19, milone+23, ziliotto+23}, Euclid \citep{milone+25}, and the Chinese Space Station Survey Telescope \citep{li+26}; see \citet{milone+22} for a review. GCs with anomalous abundances have now been found
across all environments, including the Magellanic Clouds
\citep{dalessandro+16, saracino+20, martocchia+19}, Sagittarius \citep{carretta+14}, and Fornax
\citep{larsen+14}.

Another well-established use of photometry in archaeological studies is
the pre-selection of targets for the more expensive spectroscopic
observations. The \emph{Pristine Survey} \citep{starkenburg+17} makes
use of narrow-band filters centered on the Ca H \& K lines combined with
broad-band measurements from Sloan Digital Sky Survey \citep{york+00}.
This strategy allowed for the discovery of a large sample of ancient
stars in the Galaxy. In the surveys J-PLUS and S-PLUS, a few
Galactic globular clusters have been studied with 12-band photometry
\citep{bonatto+19, hartmann+22}. 
J-PLUS data has recently been used to recover the star formation history of the Milky Way's disc, by separating its $\alpha$-enhanced and solar-scaled components \citep{alzate-trujillo+26}.

By exploiting a large set of narrow-band filters, an intermediate domain
of quasi-spectroscopy was born with the J-PAS project
\citep{jpas_redbook}. J-PAS is a large astronomical survey that aims to
map the sky in 56 optical narrow-bands plus a broad \emph{i}-band. 
The first public data release has been made
available in November 2024, and a preview of its science capabilities is
described in \citet[][hereafter, mini-JPAS]{minijpas}.

How abundance variations shape stellar photometry is well established in the literature: their signals concentrate in the ultraviolet and blue \citep{monelli+13, piotto+15}, oxygen acts mainly through molecules \citep{sbordone+11, dotter+15}, magnesium through its lines and the continuum opacity \citep{barbuy+03, cassisi+04}, and helium mainly through the stellar interior \citep{dantona+05, piotto+07}. How these effects translate into J-PAS, filter by filter and across the HR diagram, has not yet been quantified.

This is the first paper in a series aimed at exploiting J-PAS data to perform archaeological studies of resolved and unresolved stellar populations. 
We start with the case of photospheric abundances in stars to
determine how sensitive the filters are to abundance variations of
helium, carbon, nitrogen, oxygen, sodium, magnesium, calcium, and iron.
The choice of this set of chemical elements was motivated by studies of multiple
populations in globular clusters (helium, carbon, nitrogen, oxygen,
sodium), star formation time-scales in stellar
populations (magnesium, oxygen), strong features used to estimate
metallicity in the absence of reliable iron measurements (calcium) and the study of carbon-enhanced metal-poor stars (carbon).

While machine learning (ML) techniques have proliferated for deriving
stellar abundances from photometric surveys, we approach this problem
with caution. Many recent studies have trained neural networks or similar
algorithms on data samples from surveys such as
APOGEE \citep{majewski+17}, 
GALAH \citep{de-silva+15}, 
J-PLUS
\citep{yang+22, whitten+19, galarza+22, huang+24},
LAMOST \citep{luo+15},  
S-PLUS \citep{ferreira-lopes+25, whitten+21}, and
J-PAS \citep{Yuan23}
to predict varied chemical elemental abundances from broad- and narrow-band photometry. 
However, these approaches risk conflating measurement with prediction. 
When training data comprises stars from the local Galaxy, the algorithms inevitably
learn the specific chemical correlations imprinted by our neighborhood's star formation history, e.g., the relationships between
iron and $\alpha$-elements that reflect particular star formation
timescales and enrichment patterns. The fundamental issue is whether
such ML models actually \emph{measure} the, e.g., [Mg/Fe] of a given star, or simply \emph{predict} what {[}Mg/Fe{]} value
typically occurs in the solar neighborhood for a star with that
metallicity. The same approach has been applied to Gaia low-resolution spectra \citep{fallows+24, hattori25}; \citet{hattori25}, for instance, finds that his models extract information on [$\alpha$/M]
from the Na\,D and Mg\,\textsc{i} lines, which he attributes to the observed
correlation between Na and Mg abundances. This distinction becomes critical when studying stars
accreted from satellite galaxies or different Galactic environments,
which may not follow solar neighborhood correlations. 

We approach the problem by forward modelling a grid of stellar spectra with extensive coverage of atmospheric parameters and controlled, uncorrelated chemical patterns. 
This allows us to avoid the \emph{measurement-prediction} circularity delineated above, and directly test whether abundance information is genuinely encoded in the photometric data.
The choice of models over observations has two advantages:
1) we are not limited to a (relatively) small sample of stars where all the chemical elements we are interested in have been previously measured, and
2) we can simulate a large parameter space in a manner that is not biased by the star formation and chemical evolution histories of any particular population or chosen observed training set.
With an unbiased sample, we are better suited to exploit future observations of stars captured by the Galactic halo through mergers and to apply these models to integrated stellar populations, enabling modeling of a variety of star formation histories at greater distances.

Synthetic stellar libraries are a well-established tool in stellar population studies \cite[see][for a review]{coelho26}.
Many grids include abundance ratios as a dimension, typically $\alpha$-enhancement and, more recently, carbon \citep[e.g.,][]{munari+05, coelho14, meszaros+24} or adopt abundance patterns chosen for a specific science case \citep{sbordone+11, pacheco+21, branco+24}.
The grid presented here varies each element independently, over a wide range of atmospheric parameters, and it is not tied to a specific science case.
We use the grid as a forward model to establish which chemical signals are present in J-PAS photometry before any inference is attempted.
Although our analysis focuses on J-PAS, the synthetic spectra are made publicly available, tabulated in 1\,\AA\ steps, so that other photometric systems can be explored.

This paper is structured as follows:
Section~\ref{sec-method} describes how the stellar synthetic grid was computed and a comparison with previous literature works.
Section~\ref{sec-results} presents our results with discussions.
Conclusions are given in Section~\ref{sec-conclusions}.

\section{Methods}\label{sec-method}

\subsection{Codes and ingredients}\label{codes-and-ingredients}

We modeled a library of stellar photospheres and spectra using publicly
available codes and ingredients, covering a wide range of atmospheric
parameters.

Model photospheres were computed with $\texttt{ATLAS12}$
\citep{kurucz96_atlas12, ATLAS12, atlas12ascl}, a model atmosphere program which uses opacity sampling to solve the radiative transfer equations with arbitrary abundances \citep{peytremann74}. 
Models are
computed under the assumptions of static atmospheres, plane-parallel layers, and local thermodynamic equilibrium.
We adopt the same convergence criteria as in \citet{coelho14}.

Synthetic spectra were computed based on the model atmospheres for the
wavelength interval 300 to 1100$\,$nm with the code $\texttt{SYNTHE}$
\citep{kurucz_avrett81, ATLAS_LINUX}. 

Atomic opacities have been adopted
from \citet{coelho14} (in the wavelength range 300 -- 855$\,$nm) and
\citet{kurucz-lines-2018}\footnote{File {\tt gfall08oct17.dat.gz} from
  08-Oct-2017, available in
  \url{http://kurucz.harvard.edu/linelists/gfnew/}} (outside that
range). Opacities from atomic lines with predicted energy
levels\footnote{Files {\tt fclowlines.bin} and {\tt fchighlines.bin}
  from 11-Nov-2014, available in
  \url{http://kurucz.harvard.edu/linelists/linescd/}} have been included, as they are
required to accurately predict magnitudes in the blue region of the
spectrum \citep[see e.g.~discussion in][Section 3]{coelho14}. 
Molecular opacities are the same as in \citet{coelho14} with two
important updates. The line list for C$_2$ has been updated following a
file corruption identified in \citet{knowles+19}. For CN, we adopted a line list based on \citet{brooke+14} data, repacked to \texttt{SYNTHE}
format by S. Larsen, which corrects an error in the conversion of the original $f$-values to the $\log gf$ values
of the line list available at the Kurucz website \citep{larsen+22}.

Further details of the computation, including a note on the one-dimensional LTE assumption, are given in Appendix~\ref{sec-appendix-grid}. The models have been computed at the high-performance computing facility at CEFCA and at a multicore equipment in IAG using \texttt{GNU
parallel}\footnote{\url{https://www.gnu.org/software/parallel/}}
\citep{gnu_parallel}.
They are available at \url{https://specmodels.iag.usp.br} and archived at Zenodo as \texttt{jpas\_stars\_2026.11}.

\subsection{Coverage of the atmospheric
parameters}\label{coverage-of-the-atmospheric-parameters}

\begin{figure}[tbp]

\centering{
\includegraphics[width=1\linewidth,height=\textheight,keepaspectratio]{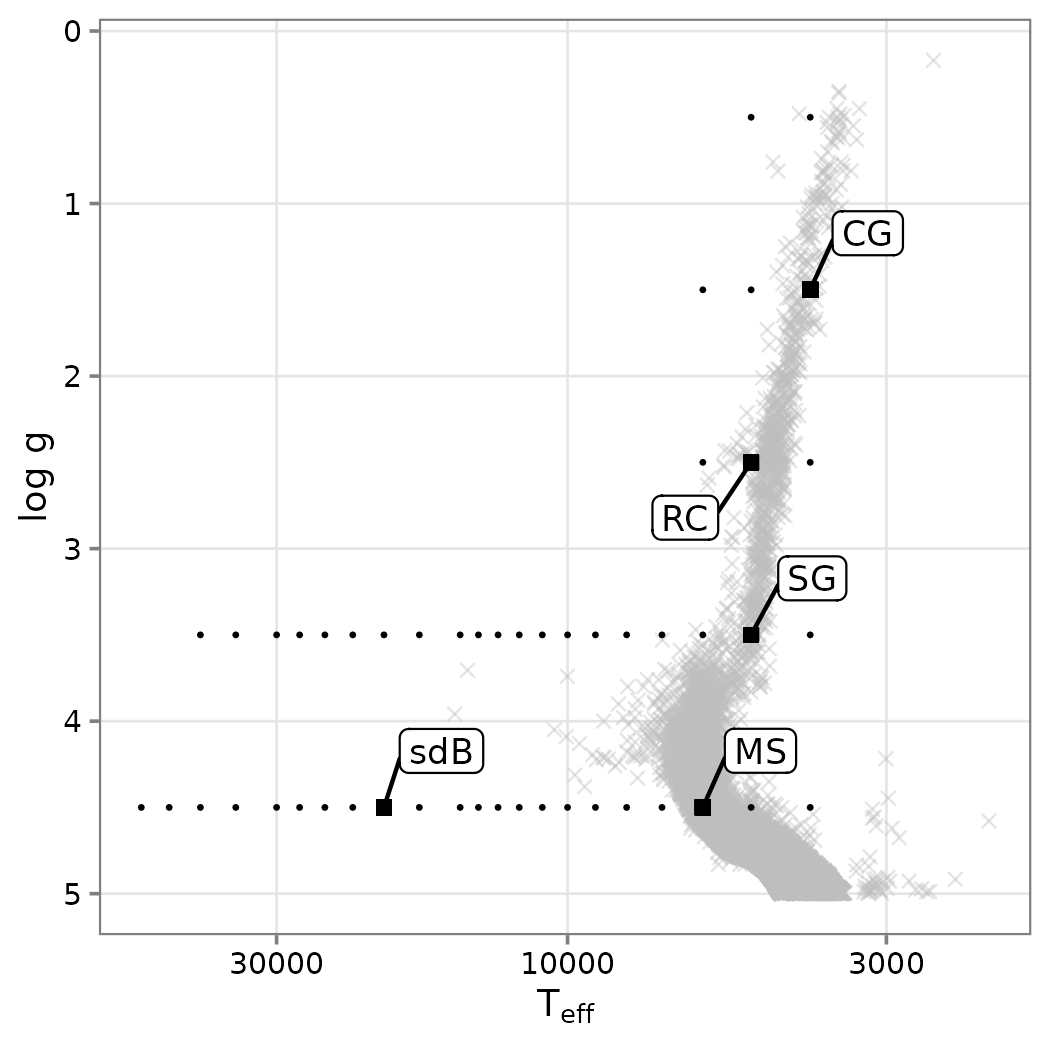}
}

\caption{\label{fig-kiel}A Kiel diagram showing the coverage of the
synthetic grid computed for this work (black symbols) and the population
expected in J-PAS footprint as simulated by Galaxy models from
literature (gray symbols). The extended coverage towards hot stars was
needed to cover the stellar locus observed in J-PLUS DR3. Black squares
mark the five representative evolutionary stages used for detailed
analysis throughout this work: hot subdwarf (sdB), main sequence (MS), sub-giant (SG), red clump (RC), and cool giant (CG).}

\end{figure}

The coverage in $T_\mathrm{eff}$ and $\log g$ has been initially chosen
to cover the expected position of the stars in the Kiel diagram, as
predicted by Besan\c{c}on\footnote{Accessible via
  \url{https://model.obs-besancon.fr/}} \citep{besancon03} and
TRILEGAL\footnote{Accessible via
  \url{http://stev.oapd.inaf.it/cgi-bin/trilegal}} \citep{trilegal12}
galaxy models. In each model, two pointings were simulated for a low (b
= 10$^{\circ}$) and a high (b = 30$^{\circ}$) galactic latitude field,
corresponding to the expected limits to be observed in J-PAS. All four
simulations (two models and two pointings) have been combined to
populate the Kiel diagram shown in Figure~\ref{fig-kiel} (grey symbols).
Upon the first comparisons of the models with observed data in the Data
Release 3 of J-PLUS (discussed later in Section~\ref{sec-stellar-loci}), it was noted that an extension
towards hotter stars was required to cover the observed stellar locus. With this
complement, the final grid is shown as black symbols in
Figure~\ref{fig-kiel}.

\phantomsection\label{cell-fig-kiel}

The microturbulent velocities $v_\mathrm{turb}$ adopted depend on the
$T_\mathrm{eff}$ range:

\begin{itemize}
\item
  in stars with $T_\mathrm{eff}< 8000\,K$ we adopt the relation in
  \citet{kirby+09} (equation 2) dependent on the surface gravity:
  $v_\mathrm{turb} = 2.13 - 0.23 \log g$;
\item
  for $T_\mathrm{eff} \geq 8000\,K$ we follow the measurements from
  \citet{landstreet+09}: in the interval
  $T_\mathrm{eff}= 8000 - 10000\,K$ we adopt
  $v_\mathrm{turb} = 2\,\mathrm{km/s}$; for
  $T_\mathrm{eff}\geq 10000\,K$ we adopt
  $v_\mathrm{turb} = 0\,\mathrm{km/s}$.
\end{itemize}

For each node in Figure~\ref{fig-kiel}, stars with different
abundances have been modeled according to the values presented in
Table~\ref{tbl-chemistry}. Two metallicity regimes were considered. In
the general regime, 5 values for $\mathrm{[Fe/H]}$ are modelled, and for
each star with a given $T_\mathrm{eff}$, $\log g$ and $\mathrm{[Fe/H]}$, 14 additional models were computed varying the other chemical elements
independently.
The second metallicity regime considered is a metal-poor regime down
to $\mathrm{[Fe/H]} = -4.0$, where each star in $T_\mathrm{eff}$,
$\log g$ and $\mathrm{[Fe/H]}$ has three different values of [C/Fe].

The abundance values for each element were selected to span the
wide ranges observed in stellar photospheres from the literature, with
particular attention to phenomena relevant to J-PAS science cases:
globular cluster multiple populations (He, C, N, O, Na variations),
$\alpha$-element studies (Mg, Ca, O), and carbon-enhanced metal-poor
stars (extended C range at low [Fe/H]). 
Detailed motivations for each element's range, including literature compilations, are provided in Appendix \ref{sec-appendix-chemistry}.

We modeled independent variations of each element rather than adopting
traditional scaling laws (e.g., $\alpha$-enhancement as a function of [Fe/H], or $\Delta$Y/$\Delta$Z for helium-enrichment relations). 
This design choice serves two purposes.
First, it allows us
to directly measure the photometric sensitivity to individual elements
without introducing \emph{ad-hoc} correlations. 
Traditional scaling laws reflect the chemical evolution history of specific stellar populations and the initial compositions of stellar interiors. 
However, photospheric abundances can depart significantly from these patterns due to processes like atomic diffusion, radiative levitation, rotational
mixing, and chemical pollution, particularly in globular cluster stars
where phenomena such as the O-Na and Mg-Al anticorrelations break the
typical abundance correlations. 
Second, by modeling elements independently, we avoid conflating the measurement capabilities of J-PAS filters with the chemical correlations imprinted by Galactic evolution.
This approach enables applications to diverse stellar populations---from stars accreted from satellite galaxies to multiple populations in globular clusters---without assuming they follow solar neighborhood abundance patterns.

\begin{table}
\caption{The chemical variations modeled in the present work. Solar
abundances from \citet{asplund+09} are
adopted.}\label{tbl-chemistry}
\begin{tabular}{ll}
\hline
Element & Values \\
\hline
\multicolumn{2}{l}{\textbf{General regime}} \\
Iron & [Fe/H] = --2.0, --1.3, --0.65, +0.0, +0.25 \\
Helium & Y = +0.15, +0.35 \\
Carbon & [C/Fe] = --0.3, +0.5 \\
Nitrogen & [N/Fe] = --0.5, +1.2 \\
Oxygen & [O/Fe] = --0.5, +0.5 \\
Sodium & [Na/Fe] = --0.5, +0.5 \\
Magnesium & [Mg/Fe] = --0.3, +0.5 \\
Calcium & [Ca/Fe] = --0.5, +0.5 \\
& \\
\multicolumn{2}{l}{\textbf{Carbon-enhanced Metal-poor regime}} \\
Iron & [Fe/H] = --4.0, --3.0, --2.0 \\
Carbon & [C/Fe] = +0.5, +1.0, +2.0 \\
\hline
\end{tabular}
\end{table}

\subsection{The grid in the context of previous work}\label{sec-grid-context}

The present grid emerges from a long tradition of general-purpose synthetic
stellar libraries, computed to serve a broad range of applications, from the
analysis of individual stars to the modelling of the integrated light of
stellar populations \citep[see][for a review]{coelho26}. 
Grids that explore abundances beyond a single metallicity measurement can be grouped into two families: 
general purpose libraries or
grids designed around a specific science application, the latter often accompanied by studies of model magnitudes and spectral indices.

Table~\ref{tbl-grid-context} compares our grid with those in literature with comparable designs and goals. 
\citet{coelho+05, munari+05, coelho14} are general purpose libraries covering a wide range of atmospheric parameters and variations of $\alpha$-enhancement. 
\citet{meszaros+24} is a recent general-purpose library that covers variations of both $\alpha$-elements and carbon abundances.
Grids designed around a science case often bring, beyond the model fluxes, studies of the effect of the chemical elements in photometric and spectroscopic observables. 
Multiple populations in globular clusters motivated the grids of \citet{sbordone+11} and \citet{branco+24}, and hot subdwarfs that of \citet{pacheco+21}. 
In all of them, elements change together: following scaling patterns in the general-purpose libraries, and in the proportions observed or expected in the target population in the science-case grids. 
This is the appropriate choice for the questions those grids address, but it is a choice about the population rather than about the atmosphere. 
A clear example is found in \citet{sbordone+11}, whose two second-generation mixtures differ only in whether the sum C+N+O is conserved, because in globular cluster stars that sum controls the stellar structure.

Our grid combines the generality of the first family, not being tied to a particular science case, yet with the element-by-element variations.
Each element is varied alone, at fixed $T_\mathrm{eff}$ and $\log g$ and over a wide range of [Fe/H], so that its signature in the emergent flux can be read without assumptions about the population it belongs to. 
The cost is that mixtures characteristic of specific populations may not be represented (see discussion about this effect in CEMP stars in Sect.~\ref{sec-cemp}); 
the gain is a grid that can serve populations other than the one it was designed for. 
A related element-by-element approach has been used to assess the abundance information contained in low-resolution spectra at $R \gtrsim 1000$ \citep{ting+17}; here we pursue the same question at the much lower resolution of narrow-band photometry ($R \sim 50$).
One-at-a-time variations have also been computed to interpret specific diagnostics: the Lick indices of stars along an isochrone of M67 \citep{tripicco+95}, and the HST colours of a main-sequence star of NGC\,2808 \citep[][their Fig.~11]{milone+15}.

\begin{table*}
\caption{Synthetic grids with abundance variations. 
$T_\mathrm{eff}$
is in K and the spectral range $\lambda$ in nm.}
\label{tbl-grid-context}
\footnotesize
\setlength{\tabcolsep}{3pt}
\begin{tabular}{lp{2.2cm}p{2.0cm}p{3.0cm}lp{2.8cm}p{2.2cm}}
\hline
Grid & $T_\mathrm{eff}$; $\log g$ & $\mathrm{[Fe/H]}$ & Abundance variations & Independent & Photometry & $\lambda$ (nm) \tabularnewline
\hline
\multicolumn{7}{l}{\textit{General-purpose libraries}} \tabularnewline
\citet{munari+05} & \raggedright 3500 -- 47\,500; 0.0 -- 5.0 & \raggedright $-2.5$ to $+0.5$ & \raggedright $[\alpha/\mathrm{Fe}] = 0, +0.4$ & No & \raggedright --- & 250--1050 \tabularnewline
\citet{coelho+05} & \raggedright F to M types, all luminosity classes & \raggedright $-2.5$ to $+0.5$ & \raggedright $[\alpha/\mathrm{Fe}] = 0, +0.4$ & No & \raggedright --- & 300--1800 \tabularnewline
\citet{coelho14} & \raggedright 3000 -- 25\,000; $-0.5$ -- 5.5 & \raggedright $-1.3$ to $+0.2$ & \raggedright Scaled-solar and two $\alpha$-enhanced families & No & \raggedright --- & \raggedright $130 - 10^5$ (low resolution); 250 to 900 (high resolution) \tabularnewline
\citet{meszaros+24} & \raggedright 2800 -- 16\,000 & \raggedright $-2.5$ to $+0.75$ & \raggedright $[\alpha/\mathrm{M}]$ and $[\mathrm{C/M}]$ scaled & No & \raggedright --- & 50--32\,000 \tabularnewline
\hline
\multicolumn{7}{l}{\textit{Grids for a specific science case}} \tabularnewline
\citet{sbordone+11} & \raggedright 8 points along one GC isochrone & \raggedright $-1.62$ & \raggedright Two mixtures with C, N, O, Na varied together; $Y = 0.246$, 0.40 & No & \raggedright Johnson-Cousins, Str\"omgren & 300--1000 \tabularnewline
\citet{branco+24} & \raggedright $\sim$3800 -- 14\,000; 1.0--5.5 & \raggedright $-1.58$, $-1.29$, $-0.77$, $-0.47$ & \raggedright GC first and second populations: C, N, O, Na and $Y$ varied together & No & \raggedright Lick and other indices; HST colours & 290--950 \tabularnewline
\citet{pacheco+21} & \raggedright 10\,000 -- 65\,000; 4.5--6.5 & \raggedright 0.0, $-1.5$ & \raggedright He-rich or He-poor, with solar or halo ($[\alpha/\mathrm{Fe}] = +0.4$) mixture & No & \raggedright HST/WFC3, Str\"omgren, SDSS & 100--1000 \tabularnewline
\hline
This work & \raggedright 4\,000 -- 50\,000; 0.5 -- 4.5 & \raggedright $-4.0$ to $+0.25$ & \raggedright He, C, N, O, Na, Mg, Ca & Yes & \raggedright J-PAS, J-PLUS pre-computed; other systems from the public spectra (1\,\AA\ steps) & 300--1100 \tabularnewline
\hline
\end{tabular}
\end{table*}

\subsection{Synthetic photometry}\label{sec-synphot}

The output flux density of the synthetic spectra is given as astrophysical
fluxes $F_\lambda$ at the surface of the star, in units of
$\mathrm{erg\,s^{-1}\,cm^{-2}}\,\mathring{\mathrm{A}}^{-1}$. Absolute physical flux
can be computed as:

\begin{equation}
f_\lambda = \pi \left(\frac{R}{d}\right)^2 F_\lambda
\end{equation}

\noindent for a star of radius $R$ and distance $d$. For the present grid, we assume one solar radius
\citep[R$_\odot = 6.9566 \cdot 10^8\,$m]{haberreiter+08} at a distance
of 10$\,$pc. 
This assumption is common among synthetic
grids of stellar spectra, as it has the advantage of facilitating the
estimation of bolometric corrections \citep[see section 2.7
in][]{casagrande_vandenberg14}.

The filter transmission curves have been obtained from
SVO Filter Profile Service\footnote{Available at
  \url{http://svo2.cab.inta-csic.es/theory/fps/}}
\citep{rodrigo+24}. With the absolute
physical fluxes and filter transmissions, synthetic photometry has been
computed for fluxes in $Jy$ and AB magnitudes following the energy
formalism of synthetic photometry \citep[see e.g.~section 2
in][]{casagrande_vandenberg14}.

\section{Results and discussions}\label{sec-results}

\subsection{A glimpse of the spectral stellar
library}\label{sec-stellar-lib}

The grid contains a total of 4\,268 models\footnote{Available at
  \url{https://specmodels.iag.usp.br} and archived at Zenodo as \texttt{jpas\_stars\_2026.11} (doi:10.5281/zenodo.25063544).}.
It forms a regular lattice in $T_\mathrm{eff}$, $\log g$ and
$\mathrm{[Fe/H]}$, with one-at-a-time abundance variations at each node
(Appendix~\ref{sec-appendix-grid}).
The grid will be populated to finer coverage in future work according to the needs of specific science applications.

To illustrate the grid, we choose five pairs of ($T_\mathrm{eff}$,
$\log g$) to represent stars in different evolutionary stages. 
These proxy stars are identified with square symbols in Figure~\ref{fig-kiel}, and correspond to the evolutionary stages listed below:

\begin{itemize}
\item
  hot subdwarf (sdB): $T_\mathrm{eff}= 20\,000\,\mathrm{K}$,
  $\log g= 4.5\,\mathrm{dex}$.
\item
  main sequence (MS): $T_\mathrm{eff}= 6\,000\,\mathrm{K}$,
  $\log g= 4.5\,\mathrm{dex}$;
\item
  sub-giant (SG): $T_\mathrm{eff}= 5\,000\,\mathrm{K}$,
  $\log g= 3.5\,\mathrm{dex}$;
\item
  red clump (RC): $T_\mathrm{eff}= 5\,000\,\mathrm{K}$,
  $\log g= 2.5\,\mathrm{dex}$, and;
\item
  cool giant (CG): $T_\mathrm{eff}= 4\,000\,\mathrm{K}$,
  $\log g= 1.5\,\mathrm{dex}$.
\end{itemize}

\begin{figure}[htbp]

\centering{

\includegraphics[width=1\linewidth,height=\textheight,keepaspectratio]{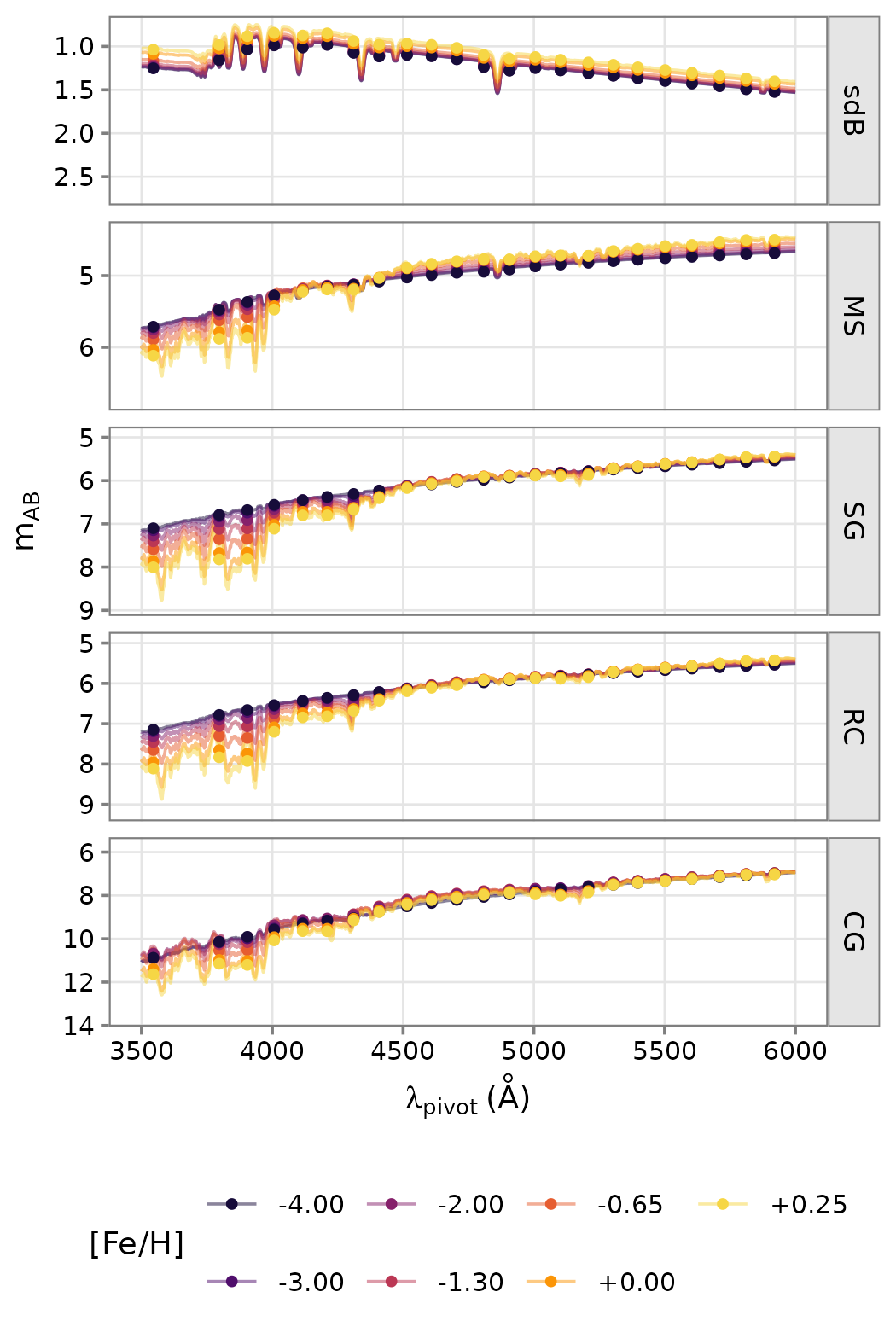}

}

\caption{\label{fig-iron-glimpse}Synthetic SEDs showing the effect of
iron abundance on synthetic stellar fluxes and J-PAS photometry. Smooth
lines represent the synthetic fluxes after applying a 20-point rolling
mean; points represent synthetic J-PAS magnitudes at the filter pivot
wavelengths. The figure shows five representative stellar types (rows; see text)
across the full metallicity range of the grid. The wavelength range
(330 -- 600\,nm) covers the blue region where chemical signatures are
strongest. This illustrates how the stellar library captures both
continuous spectral variations and the discrete photometric sampling by
J-PAS narrow-band filters.}

\end{figure}

Figure~\ref{fig-iron-glimpse} shows spectral energy distributions (SEDs)
for the selected evolutionary stages with varying iron abundance
[Fe/H], which serves as the baseline metallicity indicator. 
The SEDs are shown for the blue wavelength region ($330-600$\,nm) where chemical abundance signatures are
strongest. As metallicity increases, the spectra show systematically
decreasing flux in the blue bands due to increased line blanketing from
metal absorption lines. 

\phantomsection\label{cell-fig-iron-glimpse}

\begin{figure*}[htbp]

\centering{

\includegraphics[width=1\linewidth,height=\textheight,keepaspectratio]{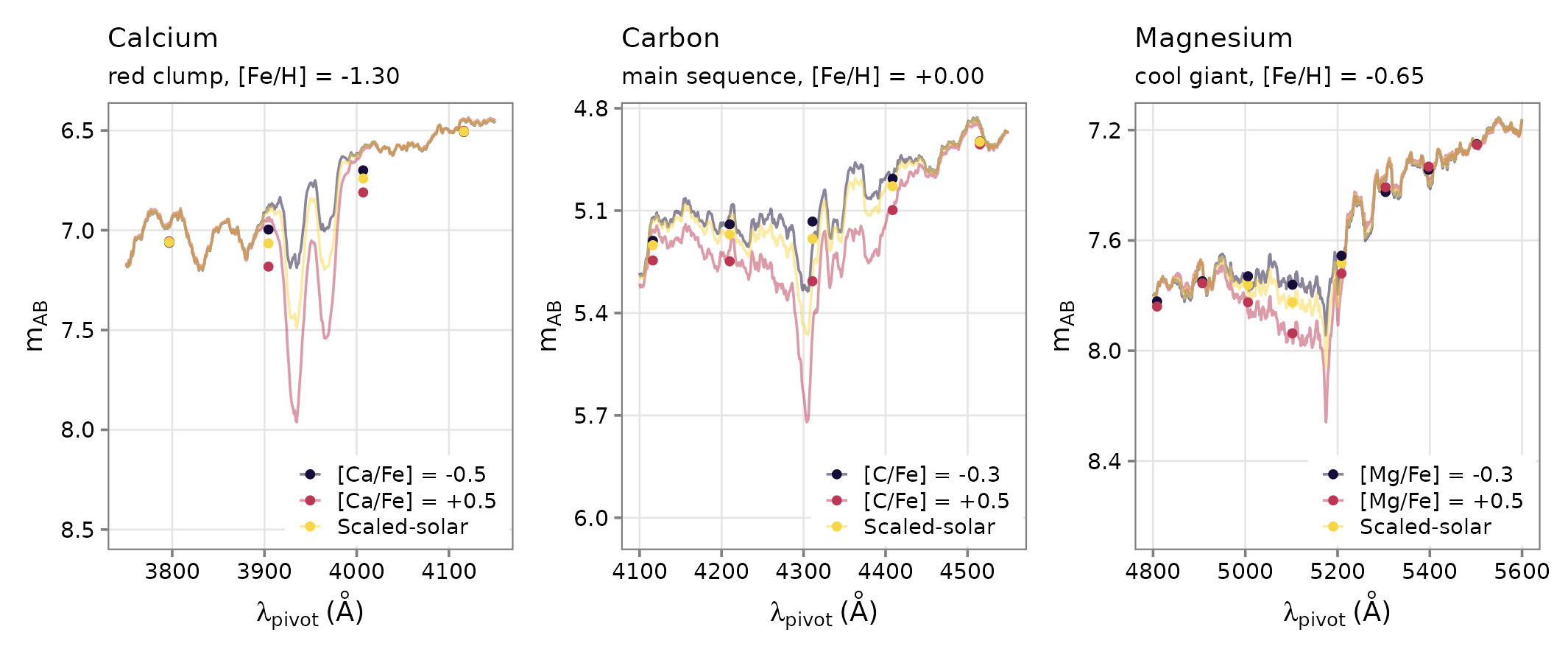}

}

\caption{\label{fig-element-showcase}Synthetic fluxes highlighting three
elements with distinctive spectral signatures. Left: Calcium (Ca II H\&K
lines) in a red clump star at [Fe/H] = -1.3. Center: Carbon (CH
G-band) in a main-sequence star at solar metallicity. Right: Magnesium
(Mg I b-triplet) in a cool giant at [Fe/H] = -0.65. Each panel shows
spectra (lines) and J-PAS photometry (points) colored by abundance
variation; line and point colors follow the viridis color scale, with
the abundance level for each color shown in the legend of each panel.}

\end{figure*}

Beyond iron, our grid includes variations of seven additional elements.
Figure~\ref{fig-element-showcase} highlights three elements with
particularly clear spectral signatures: calcium, carbon, and magnesium.
Each panel focuses on a specific wavelength region where the element's absorption features are prominent, using combinations of stellar type and metallicity that showcase the effect. The calcium panel
(left) shows the Ca II H\&K lines around 3900\,$\mathring{\mathrm{A}}$ in
a metal-poor red clump star; the carbon panel (center) displays the CH
G-band around 4300\,$\mathring{\mathrm{A}}$ in a solar-metallicity main
sequence star; and the magnesium panel (right) presents the Mg I
b-triplet around 5175\,$\mathring{\mathrm{A}}$ in a metal-poor cool
giant. 
These examples demonstrate how J-PAS narrow-band photometry can
capture element-specific spectral signatures across different stellar
evolutionary stages. 

\phantomsection\label{cell-fig-element-showcase}

\subsection{Model vs observed stellar locus}\label{sec-stellar-loci}

To assess the general quality of the models, we compare the predicted
stellar \emph{loci} with observations from J-PLUS DR-3. 
We chose J-PLUS for this model validation as it currently covers a significantly larger variety of atmospheric
parameters than current J-PAS observations, allowing us to assess the
entirety of our model grid. 

The sample is detailed in \citet{lopez-sanjuan+21} and a summary is provided below. 
The selection required: a signal-to-noise ratio
SNR $\geq$ 10 in all twelve J-PLUS passbands;
 {SExtractor} photometric flag equal to zero; and 
 morphological \texttt{class\_star} \textgreater{} 0.1.
J-PLUS photometry was measured in 6 arcsec diameter apertures, corrected for aperture effects to retrieve total stellar fluxes, and extinction corrected using maps from \citet{schlegel+98} combined with a Galactic disk model scaled by stellar distance. 
J-PLUS sources were cross-matched against the Gaia DR3 catalog using a 1.5 arcsec radius, retaining only Gaia sources with valid photometry in $G$, $G_{\rm BP}$, and $G_{\rm RP}$. 
Sources with multiple Gaia counterparts were discarded to ensure clean matches.
The final calibration sample
comprises 1.9 million unique high-quality stars. 

\begin{figure*}[htbp]

\centering{

\includegraphics[width=1\linewidth,height=\textheight,keepaspectratio]{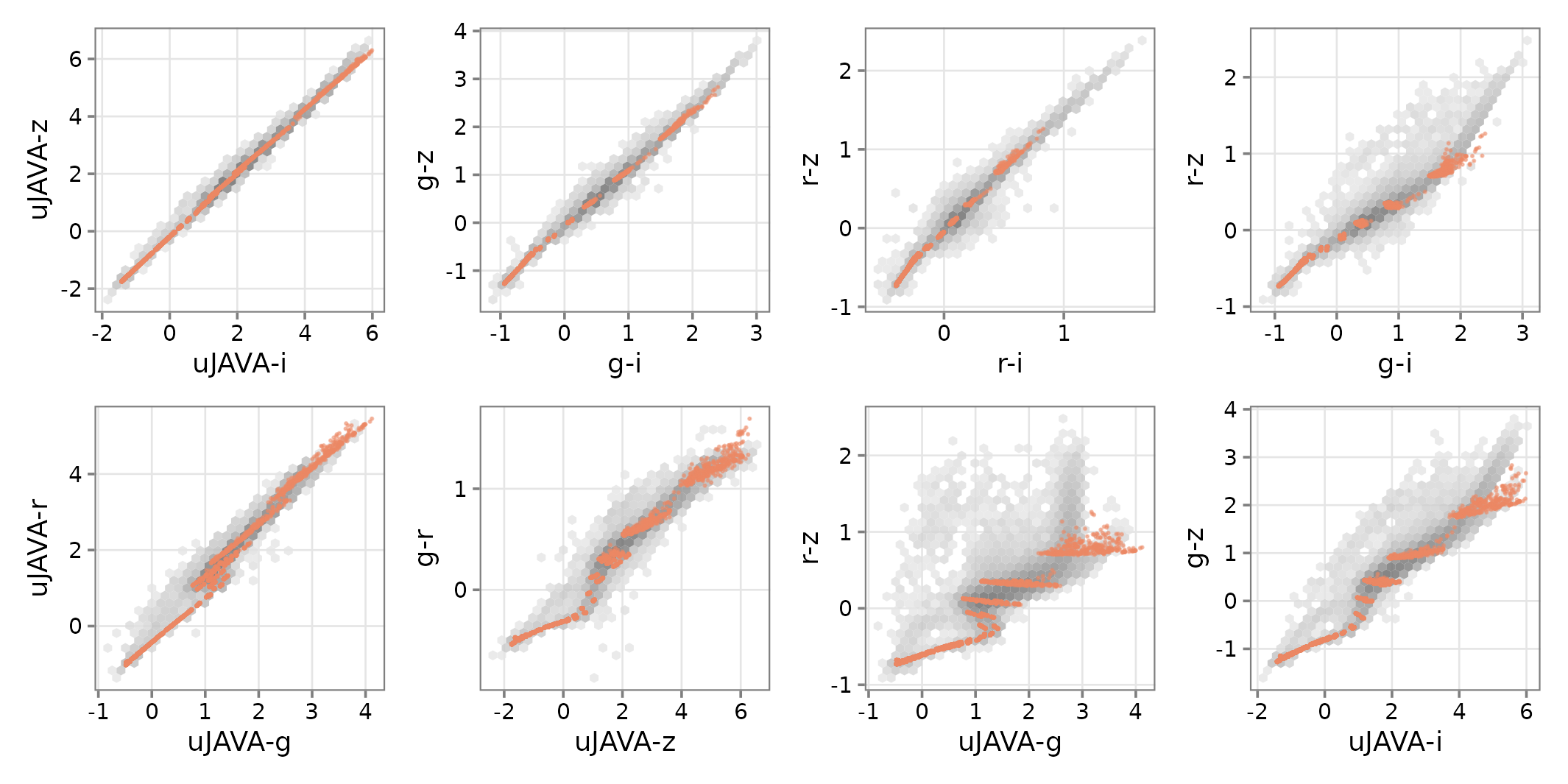}

}

\caption{\label{fig-stellar-loci}The stellar locus represented in
different color projections. Orange symbols correspond to the synthetic
colors obtained from the synthetic stellar grid presented in this work;
grey hexbins correspond to a subset of J-PLUS DR3 stars with SNR $\geq$
10 in all bands. The synthetic colors represent well the observations
in most of the \emph{loci}. The regions which are not covered correspond
to stars which are not modeled in the present grid, namely: (1) hot
binary stars seen as a `blue loop' in panels featuring the uJAVA filter
(most visible in the lower middle panel, $\mathrm{uJAVA}{-}g$ vs $r{-}z$);
(2) the cool dwarfs which appear as an extended red wing at red colors
(most visible in the lower right panel, $g{-}z$ vs $\mathrm{uJAVA}{-}i$).}

\end{figure*}

When comparing models to observations, it is convenient to work in the space of colors, i.e., flux ratios: as per Eq.~1, the constants ($\pi$, stellar radius, and distance) cancel out, effectively rendering the analysis distance- and size-agnostic.
In Figure~\ref{fig-stellar-loci} we compare our models to J-PLUS DR3 observations. We focus on broadband colors as they reflect the general structure of the model atmosphere and show smaller observational errors.
The synthetic colors from our model grid (orange points) show remarkable agreement with the
observed stellar locus (grey hexbins) across most color-color
diagrams. The models trace the main stellar sequence with high fidelity,
successfully reproducing the characteristic shape and extent of the
locus in all projections. In several panels featuring uJAVA colors
(e.g., uJAVA-g \emph{vs} r-z), a distinct blue loop
is visible in the observations that extends westward from the main
locus. These are hot binary systems, which are not included in our
single-star model grid and thus remain unmodeled as expected. At the red
end of some color projections (most notably g-z \emph{vs} uJAVA-i), the models cease to track the observational locus, which
extends to significantly redder colors. Given the high density of points
and the color range (g-z $\gtrsim$ 2), this red wing likely corresponds
to cool M dwarfs, a regime where $\texttt{ATLAS12}$ model atmospheres are known to have limitations due to incomplete molecular opacity treatments. 
We also note the presence of scattered points above the main
locus in some panels (e.g., r-z \emph{vs} uJAVA-g), forming a diffuse
cloud atop the primary stellar sequence. The nature of these objects
remains unclear and warrants further investigation -- possibilities
include photometric outliers, peculiar stars with emission features, or
binary systems.

\phantomsection\label{cell-fig-stellar-loci}

\subsection{Sensitivity of the filters to the stellar atmospheric
parameters}\label{sec-atmpars}

As argued earlier, colors are more convenient to work with than magnitudes; moving to colours, however, increases the number of features: with 57 individual magnitudes, the number of unique color combinations is $C(57,2) = 1596$.

We ranked all 1596 colours by their sensitivity to $T_\mathrm{eff}$, $\log g$, and $\mathrm{[Fe/H]}$ using the coefficient of determination $R^2$ from a locally weighted nonparametric regression \citep[{\tt filterVarImp} in \texttt{caret} v7.0.1;][]{r-caret-2008, guyon+03}.
The nonparametric method accommodates possible nonlinear relationships between colours and atmospheric parameters.
We tested the robustness of these rankings by repeating the selection on random subsets of the grid and by removing entire $T_\mathrm{eff}$ or $\mathrm{[Fe/H]}$ nodes (Appendix~\ref{sec-appendix-robustness}).

\begin{figure*}[htbp]

\centering{

\includegraphics[width=1\linewidth,height=\textheight,keepaspectratio]{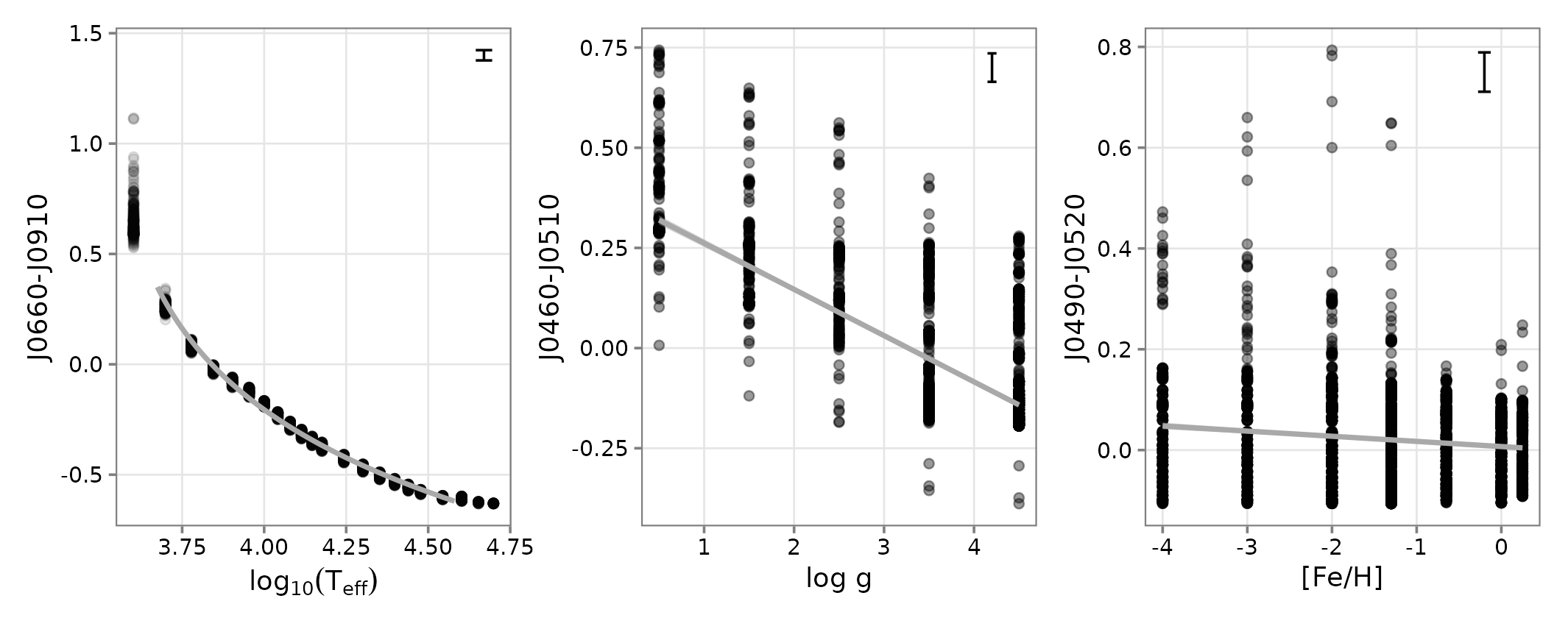}

}

\caption{\label{fig-feature-selection}
The dependence of the atmospheric parameters on the most sensitive colors as identified by the filter selection. 
The left-hand panel shows color J0660-J0910 against
$\log(T_\mathrm{eff})$; middle panel shows J0460-J0510 against $\log g$, and;
right-side panel shows J0490-J0520 against [Fe/H].
Model stars from the grid are shown as black points. 
Black error bars are shown in the top-right of each panel, representing typical photometric uncertainties from a bootstrap analysis.
The gray line in the left panel shows the exponential fit to Eq.~2 for guidance.
Gray lines in the middle and right panel are linear regressions to guide the eye. }

\end{figure*}

We illustrate the parameters $\log_{10}(T_\mathrm{eff})$, $\log g$ and $\mathrm{[Fe/H]}$ against the most sensitive color in Figure~\ref{fig-feature-selection}.
Black error bars in the top right of each panel show typical photometric uncertainties drawn from mini-JPAS stars in \citet{Yuan23} (Appendix ~\ref{sec-errors}). 

The colour most sensitive to $\log_{10}(T_\mathrm{eff})$ is J0660-J0910 ($R^2$ =
0.99; left-side panel), showing a remarkably good correlation. This color is recovered in all random subsets retaining 90\% of the grid in the robustness tests. 
Depending
on the use of $T_\mathrm{eff}$, $\log_{10}(T_\mathrm{eff})$ or
$\theta = 5040/T_\mathrm{eff}$ as the dependent variable, the most
sensitive colors vary, yet in all cases colors combining J0650 or J0660
with J0830, J0910 or J1007 always rank high ($R^2$ \textgreater{} 0.98).

For $\log g$ (middle panel) there is a good correlation with color
J0460-J0510 ($R^2$ = 0.54) yet with considerably more spread. 
This color is also selected in 94 of 100 random subsets retaining 90\% of the grid.
Deleting an entire $T_\mathrm{eff}$ or $\mathrm{[Fe/H]}$ node from the grid leaves the first two rankings in place in nearly all cases; where the leading colour changes, it is replaced by an adjacent colour over the same spectral region. The only exception is the node of the 4\,000\,K models, whose removal hands the gravity sensitivity to J0850-J0870 (Ca\,\textsc{ii} infrared triplet).

We adopt $\mathrm{[Fe/H]}$ as a first proxy for metallicity (right-side panel), with J0490-J0520 ranking as the most sensitive color across the full grid, with $R^2$ = 0.11. 
When restricted to the general metallicity regime ([Fe/H] $\geq -2.0$, excluding extreme carbon enhancement), J0600-J0620 emerges as the leading color at $R^2$ = 0.12; the difference is not significant in absolute terms, and in both cases the low $R^2$ indicates that [Fe/H] determination requires a multivariate approach.
The picture of the robustness tests is looser compared to the previous parameters: 
the leading colour
depends on cool stars being represented in the sample, and is displaced when the
models at 4\,000 or 5\,000\,K are removed; when a metal-rich node is removed instead,
it shares the lead with colours covering the Ca\,\textsc{ii} lines.

\phantomsection\label{cell-fig-feature-selection}

The tight correlation of $T_\mathrm{eff}$ with single colours prompts a parametric calibration.
Among several parametrizations tested (linear $T_{\mathrm{eff}}$, $\log_{10}(T_{\mathrm{eff}})$, $\theta = 5040/T_{\mathrm{eff}}$), an exponential fit to $\log_{10}(T_{\mathrm{eff}})$ \emph{vs} J0660-J0910 gives the best residual structure.
We propose the following relationship for a first-order determination of $T_{\mathrm{eff}}$ from extinction-corrected J-PAS photometry:

\begin{equation}
\begin{split}
\log_{10}\left(\frac{T_{\mathrm{eff}}}{\mathrm{K}}\right) = 3.4902 + 0.3500 \times  e^{-1.8325 \times C},\\
\text{where } C = \mathrm{J0660} - \mathrm{J0910}
\end{split}
\end{equation}

This relationship achieves $R^2$ = 0.9944 with an intrinsic scatter of
$\sigma$ = 0.0228 $\log_{10}(T_{\mathrm{eff}})$, corresponding to
$\sim$5.4\% uncertainty in linear temperature units.

The parametric relationship in Eq.~2 was fitted to the whole domain available (Section \ref{coverage-of-the-atmospheric-parameters}).
Yet, due to edge effects, we recommend restricting its use to the colour interval $-0.62 \leq (J0660-J0910) \leq +0.35$\,mag, spanned by our models with $5000 \leq T_{\mathrm{eff}} \leq 40\,000$\,K.
At the cool end, the colour spread at fixed temperature increases, mostly driven by metallicity, and the grid does not reproduce the coolest stars in all colour combinations (Section \ref{sec-stellar-loci}).
At the hot end, the exponential saturates and the predicted temperatures become increasingly compressed, failing to recover temperatures above $\sim$40\,000\,K.
This relation is proposed as an inexpensive first-order determination of $T_{\mathrm{eff}}$  based on a single color and covering a vast range of atmospheric parameters.
The relation can be further refined to include different parametrizations, sub-samples and evolutionary-phase dependence, in line with what is practiced in literature  \citep[e.g.][]{casagrande+10, casagrande_vandenberg14}.
We plan to further explore that in a companion paper in this series, and to compare with existing $T_{\mathrm{eff}}$--color relations derived for J-PAS from empirical spectral libraries for FGK dwarfs \citep{rodrigo+24}.

The same $R^2$ ranking applied to all modeled abundances (He, C, N, O, Na, Mg, Ca) yields uniformly weak single-color sensitivities ($R^2 \leq$ 0.12; Table~\ref{tbl-r2-metric}), confirming that no individual J-PAS color can constrain abundances across the parameter space covered by our grid, and that multivariate approaches are required.

\subsection{The chemistry signal in the general metallicity regime}\label{sec-general-metallicity-regime}

We now turn to the central question motivating this work: which chemical abundances can J-PAS detect, and under what conditions? 
To address this, we quantify the photometric sensitivity of J-PAS filters to
abundance variations across our model grid, focusing on stars with
$\mathrm{[Fe/H]}\geq -2.0$ (the metal-poor regime is treated
separately in Section \ref{sec-cemp}).

\begin{figure*}[htbp]
\includegraphics{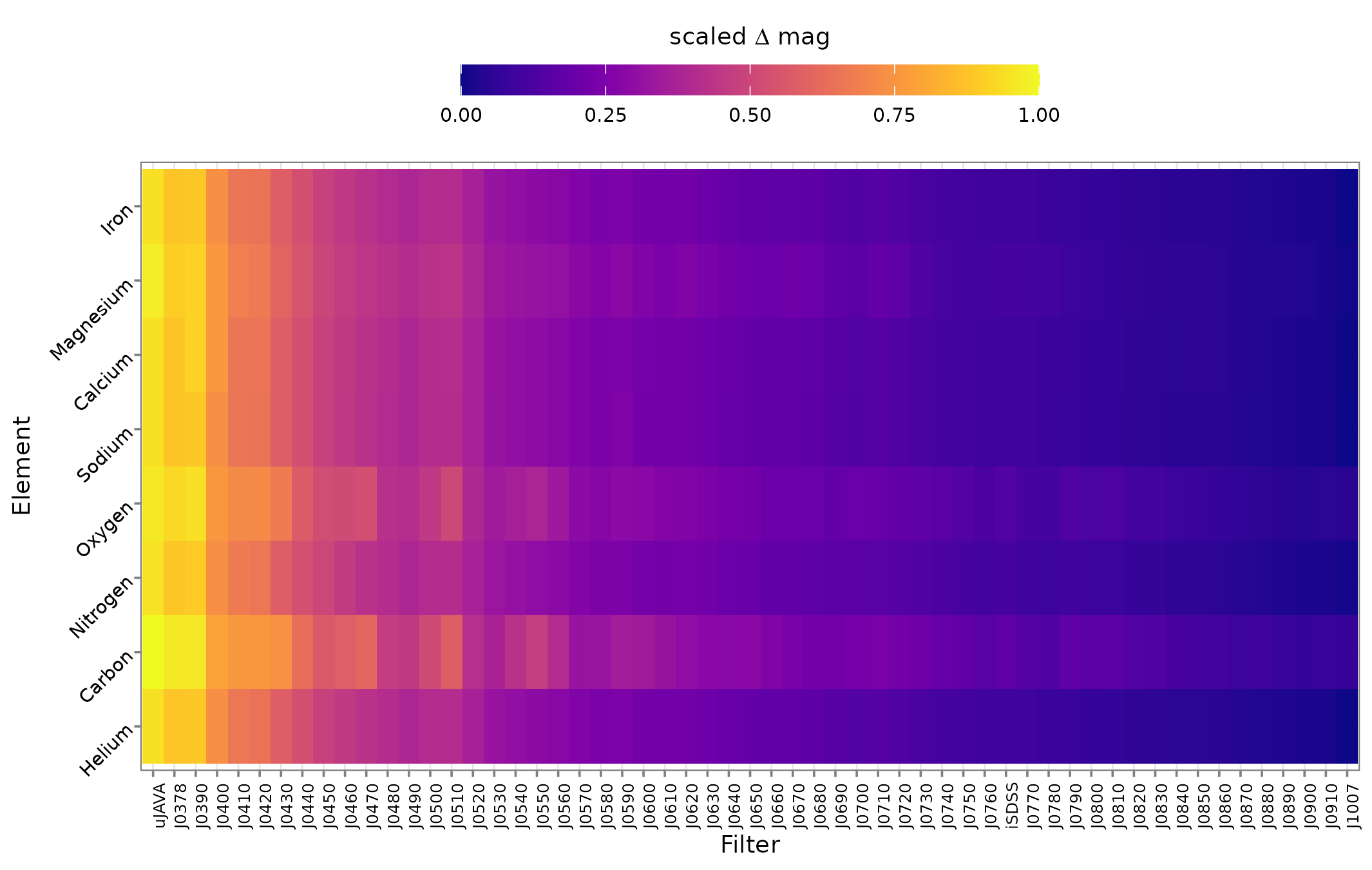}
\caption{\label{fig-chemical-matrix}A representation of the effect of different chemical elements (in rows) on the J-PAS pass-bands, ordered by $\lambda_{pivot}$ (in columns). 
The color scale indicates the maximum {absolute} magnitude change {$|\Delta m_{\mathrm{AB}}|$} produced by each element's abundance variation (general regime in Table~\ref{tbl-chemistry}), computed across all stellar types and scaled to [0, 1] for visualization. 
Most of the chemical variation is seen in the bluer bands. Carbon and oxygen are the only two elements visibly affecting the entire wavelength range, with magnesium also showing an extended effect, albeit less pronounced. }
\end{figure*}

Figure~\ref{fig-chemical-matrix} provides an overview of chemical
sensitivity across the J-PAS filter set. 
Two patterns emerge
immediately. First, a pronounced wavelength gradient concentrates the strongest chemical signals in the bluest filters ($\lambda$ \textless{} 5000\,$\mathring{\mathrm{A}}$), in agreement with previous studies of light-element variations, which find their effects concentrated in the blue and near ultraviolet \citep{sbordone+11, branco+24}, the premise of ultraviolet studies of multiple populations \citep{monelli+13, piotto+15}.
Second, carbon and oxygen affect the
broadest wavelength ranges, influencing filters across the entire
optical spectrum, with magnesium being the next to affect all bands below $\lambda$ \textless{}
7000\,$\mathring{\mathrm{A}}$.
These larger photometric variations identify these three elements as the most promising targets for abundance determination with J-PAS photometry.

To move beyond this qualitative overview, we quantify element-specific sensitivity as a function of wavelength, stellar evolutionary stage, and iron abundance (Figures \ref{fig-carbon} to \ref{fig-helium}). 
{We quantify the photometric response to each element as follows.}
For each representative stellar type (fixed $T_{\mathrm{eff}}$ and $\log g$ combinations defined in Section~\ref{sec-stellar-lib}; see Figure~\ref{fig-kiel}), we vary only the target element's abundance across the range specified in Table~\ref{tbl-chemistry}.
{In each filter and at each iron abundance, we then compute
$\Delta m_{\mathrm{AB}} = m_{\mathrm{AB}}(\textrm{highest abundance}) - m_{\mathrm{AB}}(\textrm{lowest abundance})$.
The sign carries physical information: positive values mean that the star becomes fainter in that filter as the abundance increases, typically through added line or molecular absorption, and negative values that it becomes brighter, through changes in the atmospheric structure that redistribute the flux.
The element-specific figures show $\Delta m_{\mathrm{AB}}$ for every iron abundance, and detectability is assessed on its absolute value.}

To establish practical detectability criteria, we adopt
$|\Delta m_{\mathrm{AB}}| \geq 0.1$ mag as our threshold for a measurable
chemical signal. 
This threshold is a requirement on the data: 
a 0.1 mag signal becomes comparable to the photometric uncertainty of SNR $\sim 10$, whatever the
observing conditions.
As an indication of the depth involved, J-PAS observations reach
SNR $\sim 10$ at $m_{\mathrm{iSDSS}} \sim 22$; the depth reached in each
filter, and its dependence on spectral type, will be characterised for the
survey in a dedicated work (Ederoclite et al., in prep.). 
Since chemical signals typically extend over several
adjacent filters, their combined significance is higher than that of any single
band. 
We organize our findings by signal strength; 
the detectability tiers below apply wherever this requirement is met,
band by band.

\subsubsection{Elements with robust detectability}\label{elements-with-robust-detectability}

\begin{figure}[htbp]

\centering{

\includegraphics[width=1\linewidth,height=\textheight,keepaspectratio]{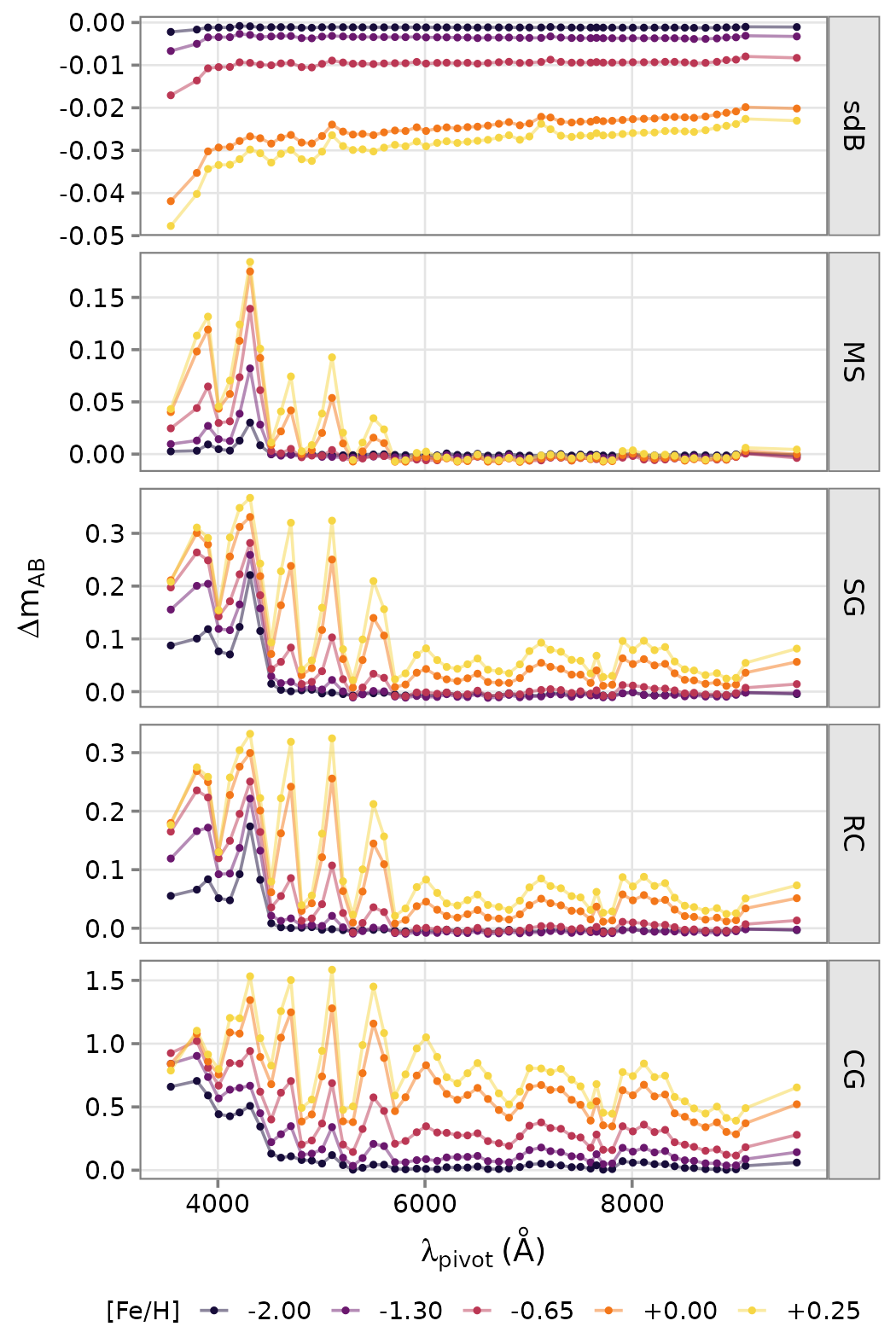}

}

\caption{\label{fig-carbon}Sensitivity of J-PAS filters to carbon
abundance variations. The plot shows magnitude differences
($\Delta m_{AB}$) between maximum and minimum carbon abundances as a
function of filter pivot wavelength, faceted by stellar evolutionary
stage. Carbon produces strong signatures across all stellar types, with
particularly prominent effects in cooler giants. Panels from top to
bottom: sdB ($T_\mathrm{eff}$ = 20,000\,K, $\log g$ = 4.5), MS
(6,000\,K, 4.5), SG (5,000\,K, 3.5), RC (5,000\,K, 2.5), and CG
(4,000\,K, 1.5).}

\end{figure}

\emph{Carbon.} Carbon abundance variations produce the strongest and
most consistent photometric signatures across our model grid
(Figure~\ref{fig-carbon}). The signal exceeds our 0.1 mag threshold in
all evolutionary phases except sdB, with particularly
strong effects in cool evolved stars. 
Cool giants may show variations exceeding 1 magnitude in the bluest J-PAS bands, driven by the strong sensitivity of the near-UV continuum to carbon abundance through molecules (CH, CN, CO).
In CGs with [Fe/H] $\gtrsim -0.65$, carbon can be detected across the whole wavelength range.
These results are valid for the general regime in Table \ref{tbl-chemistry} where the maximum carbon-enhancement is [C/Fe] $ = +0.5$. 
Larger enhancements are discussed separately in Section \ref{sec-cemp}, dedicated to the case of carbon-enhanced metal-poor stars.

\phantomsection\label{cell-fig-carbon}

\begin{figure}[htbp]

\centering{

\includegraphics[width=1\linewidth,height=\textheight,keepaspectratio]{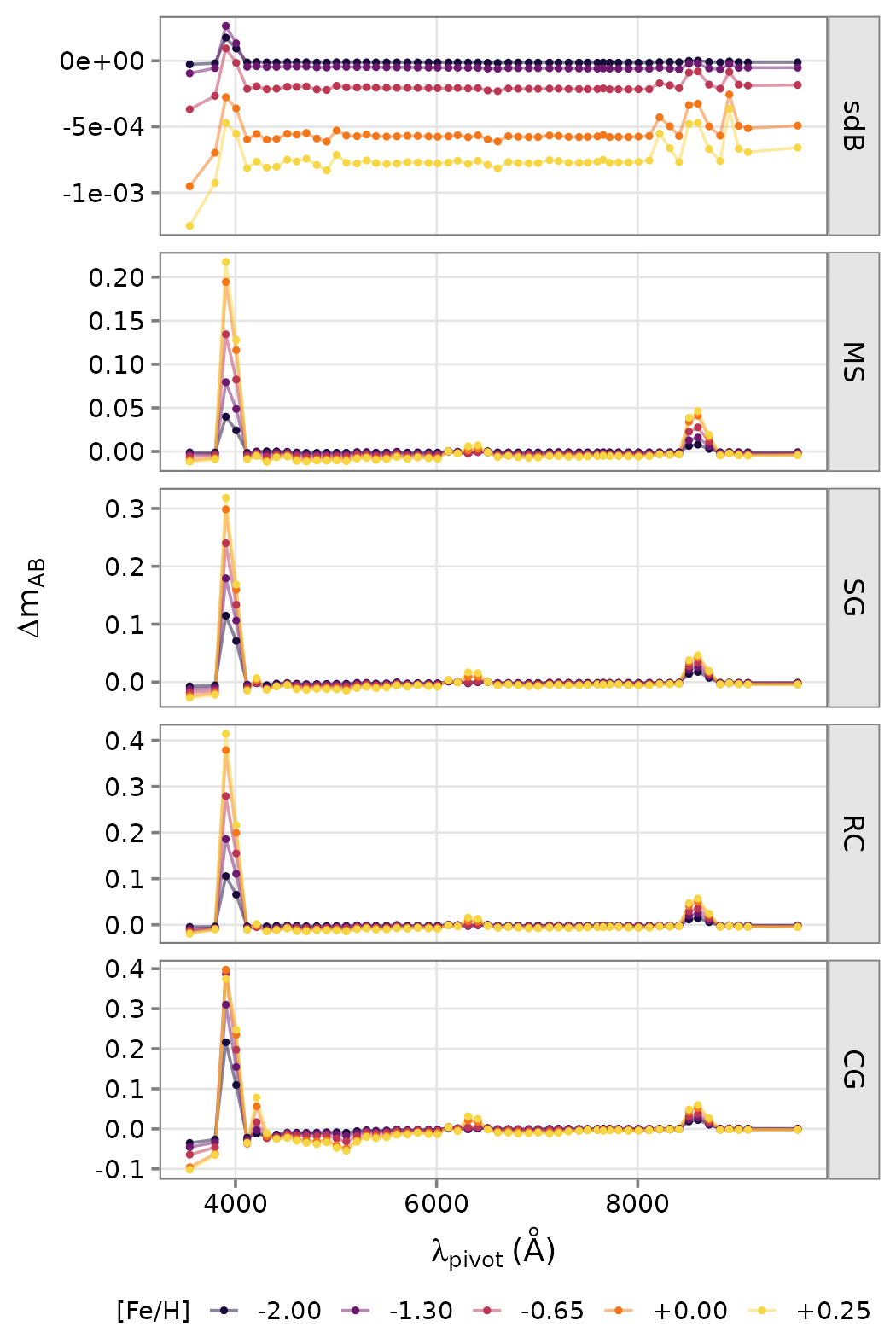}

}

\caption{\label{fig-calcium} The same as Fig. \ref{fig-carbon} for calcium abundance variations. The Ca II H\&K lines near 3934/3968 A and the infrared triplet near 8500 A are the main diagnostic features. 
}

\end{figure}

\emph{Calcium.} The Ca II H\&K resonance lines ($\lambda$ 3934,
$\lambda$ 3968 $\mathring{\mathrm{A}}$) produce unambiguous photometric
signatures in J-PAS filters centered on this wavelength region
(Figure~\ref{fig-calcium}). The signal comfortably exceeds our
detectability threshold for all evolutionary phases except sdB, making [Ca/Fe] measurements feasible even at the
lowest metallicities ([Fe/H] = --2.0) in our general regime. 
The calcium sensitivity arises from direct absorption in these strong resonance lines, making it one of the most straightforward abundance diagnostics available to J-PAS.
While the Ca II
infrared triplet ($\lambda$8498, $\lambda$8542, $\lambda$8662\,$\mathring{\mathrm{A}}$) also produces detectable features, its signal
remains modest ($\Delta m_{\mathrm{AB}} \lesssim 0.1$ mag) compared to
the H\&K lines. 

\phantomsection\label{cell-fig-calcium}

\subsubsection{Context-dependent
detectability}\label{context-dependent-detectability}

\begin{figure}[htbp]

\centering{

\includegraphics[width=1\linewidth,height=\textheight,keepaspectratio]{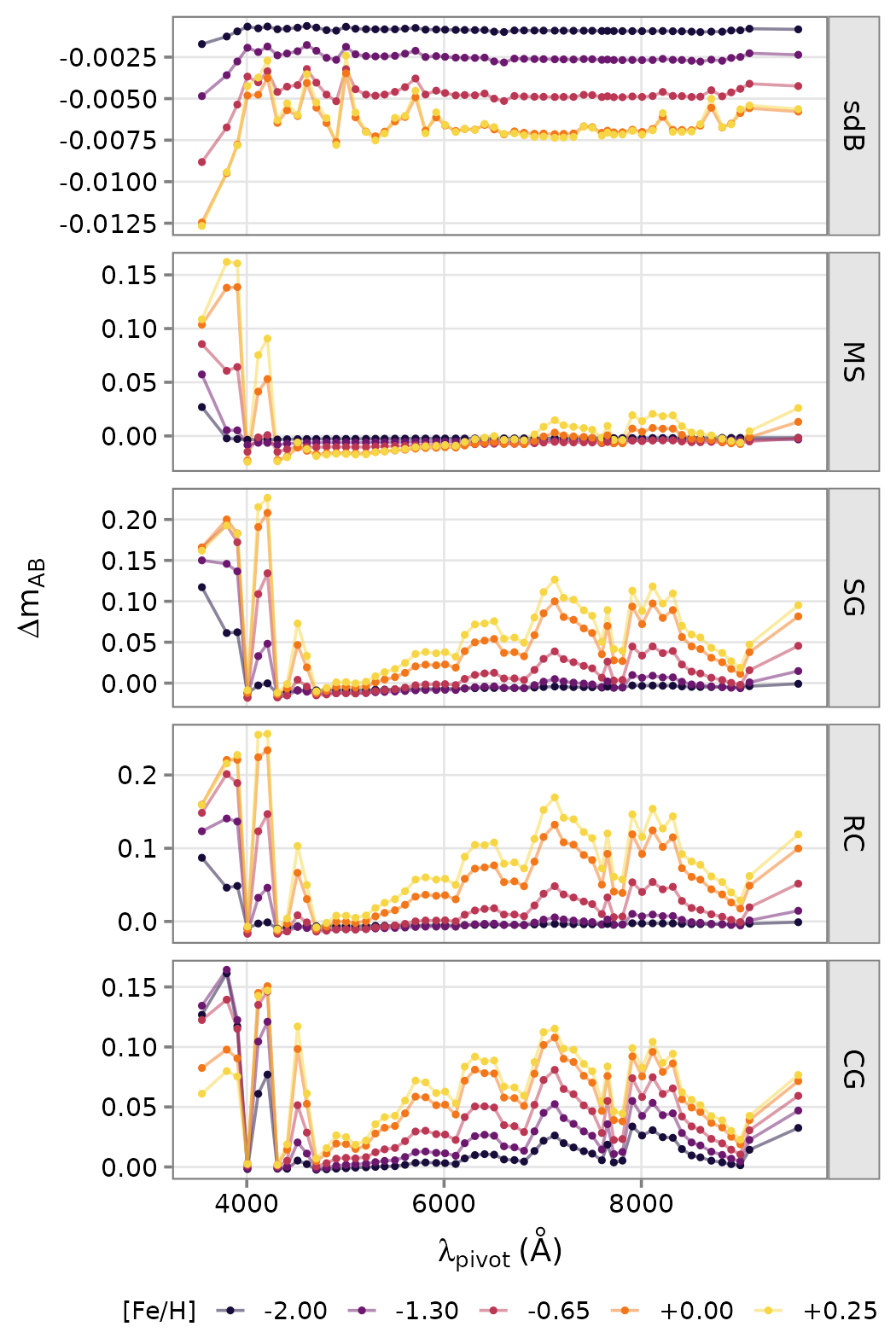}

}

\caption{\label{fig-nitrogen}The same as Fig. \ref{fig-carbon} for nitrogen abundance variations. Nitrogen sensitivity is strongest in the blue bands due to CN molecular features. 
}

\end{figure}

\emph{Nitrogen.} Nitrogen presents a more nuanced detectability
picture (Figure~\ref{fig-nitrogen}). The photometric signal reaches our
0.1 mag threshold in blue-wavelength filters for evolved stars
(SG, RC, CG) at most metallicities, but
remains below the threshold for MS and sdB
stars. This sensitivity stems primarily from CN molecular bands
affecting the blue bands. 
Cool giants exhibit a
metallicity-dependent wavelength pattern: the nitrogen signal
strengthens toward lower
[Fe/H] in blue bands ($\lambda$ \textless{} 5000
$\mathring{\mathrm{A}}$) but shows the opposite trend in redder bands
($\lambda$ \textgreater{} 6000\,$\mathring{\mathrm{A}}$), where higher metallicity enhances the CN band strength. This dual behavior suggests that [N/Fe] measurements with J-PAS will be most reliable for red evolved stars.
This agrees with \citet{sbordone+11}, who find the photometric effect of light-element variations in globular cluster stars to be dominated by nitrogen, through molecular bands at wavelengths shorter than about 400\,nm, and largest on the red giant branch and the lower main sequence; \citet{branco+24} likewise find non-negligible effects on CN-sensitive spectral indices. The lower main-sequence stars of \citet{sbordone+11} are cooler than our MS proxy (6000\,K), where molecular bands are weak.

\phantomsection\label{cell-fig-nitrogen}

\begin{figure}[htbp]

\centering{

\includegraphics[width=1\linewidth,height=\textheight,keepaspectratio]{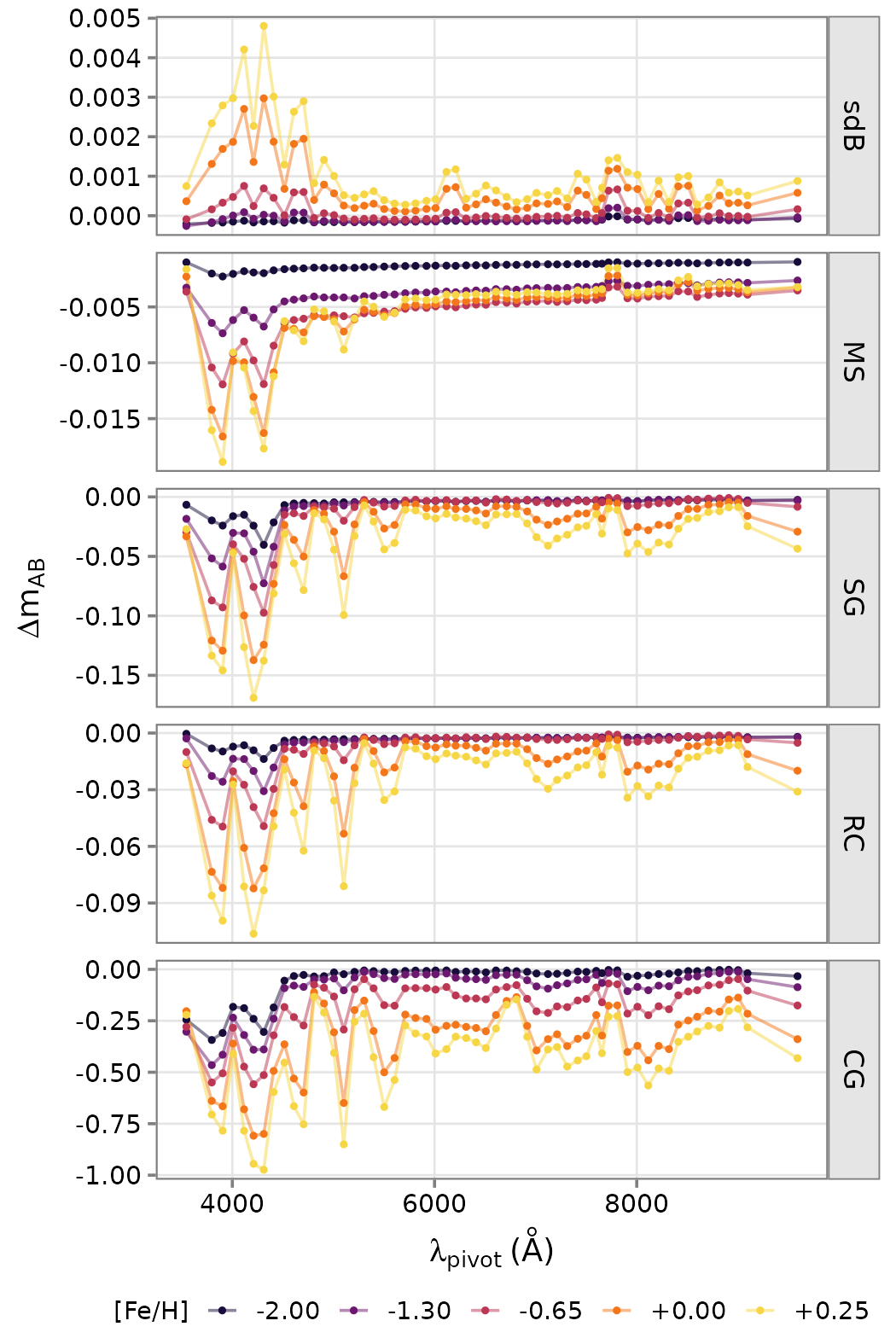}

}

\caption{\label{fig-oxygen}The same as Fig. \ref{fig-carbon} for oxygen abundance variations. Oxygen sensitivity is pronounced in cool giants due to molecular equilibrium effects.}

\end{figure}

\emph{Oxygen.} As established in the literature \citep[e.g.][]{sbordone+11, milone+12, dotter+15, salaris+19, marino+24}, oxygen sensitivity operates primarily through indirect
effects---specifically, oxygen's role in molecular equilibrium that
redistributes flux in the atmospheres of cool, low-gravity
stars---rather than through direct detection of atomic oxygen features.
In the J-PAS filters, oxygen variations in cool giants produce signals exceeding 0.1 mag
across a broad wavelength range, with {$|\Delta m_{\mathrm{AB}}|$ reaching $\sim${1}\,mag} in blue filters at higher metallicities (Figure~\ref{fig-oxygen}).
In cool giants the oxygen signal is amplified by molecular equilibrium: lowering [O/Fe] by 0.5\,dex raises C/O from its solar value of $\sim$0.55 to above unity, so that carbon is no longer locked in CO and the C$_2$ and CN bands take over the blue part of the spectrum.
{The signal weakens for less-evolved stars: SG and RC stars reach
$|\Delta m_{\mathrm{AB}}| \sim$ 0.1--0.17\,mag at relatively high [Fe/H], mostly in
the blue bands, while main-sequence stars (MS) exhibit no detectable oxygen
signature.}
Consequently, [O/Fe] measurements will be feasible for cool
giants {and, at high metallicity, for subgiants and red clump stars, but not for main-sequence or hotter stars}.

\phantomsection\label{cell-fig-oxygen}

\begin{figure}[htbp]

\centering{

\includegraphics[width=1\linewidth,height=\textheight,keepaspectratio]{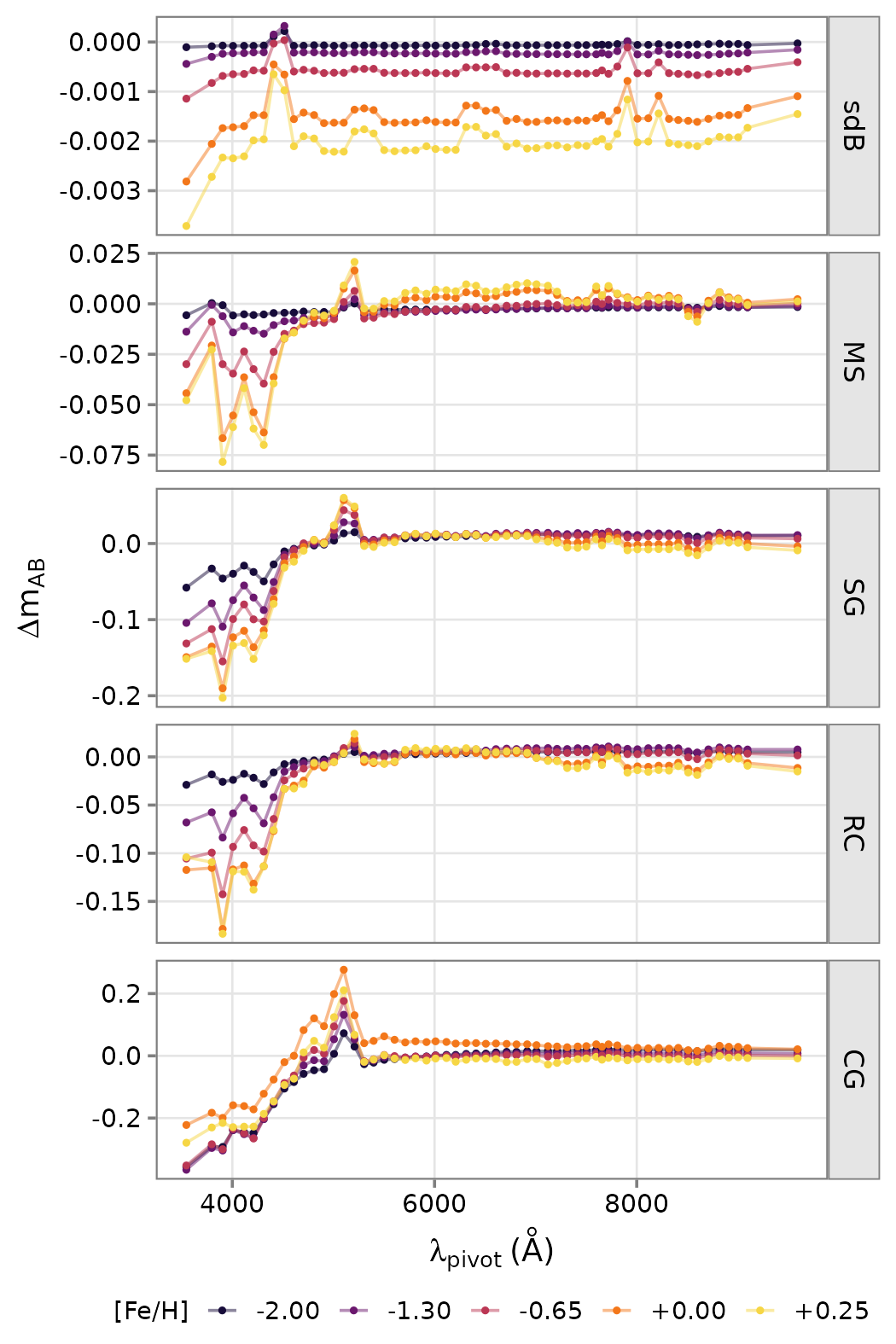}

}

\caption{\label{fig-magnesium}The same as Fig. \ref{fig-carbon} for magnesium abundance variations. Magnesium affects both direct features (Mg b triplet) and continuum opacity through electron donation. 
}

\end{figure}

\emph{Magnesium.} Magnesium abundance variations produce detectable
signals in SG and CG, with
$\Delta m_{\mathrm{AB}}$ exceeding our 0.1 mag threshold in
blue-wavelength filters and relatively high metallicities
(Figure~\ref{fig-magnesium}). While the
classic Mg I b triplet ($\lambda$ 5167, $\lambda$ 5173, $\lambda$ 5184
$\mathring{\mathrm{A}}$) produces a strong signal in cool
giants, reinforced by MgH bands \citep{barbuy+92}, much of magnesium's sensitivity in the blue arises through the continuum.
Magnesium is a major electron donor, so its abundance raises the H$^-$ continuum opacity and weakens line absorption relative to it \citep{barbuy+03, coelho+05}, and its bound-free edge near 2500\,$\mathring{\mathrm{A}}$ redistributes flux towards longer wavelengths \citep{cassisi+04}.
These continuum effects, rather than the detection of specific magnesium absorption features,
accounts for the broad wavelength distribution of sensitivity
concentrated blueward of 5000\,$\mathring{\mathrm{A}}$. 
J-PAS should therefore provide [Mg/Fe] constraints for red evolved stars, though its interpretation requires recognizing that the signal reflects both direct line absorption and indirect continuum modification.

\phantomsection\label{cell-fig-magnesium}

\subsubsection{Challenging detectability}\label{challenging-detectability}

\begin{figure}[htbp]

\centering{

\includegraphics[width=1\linewidth,height=\textheight,keepaspectratio]{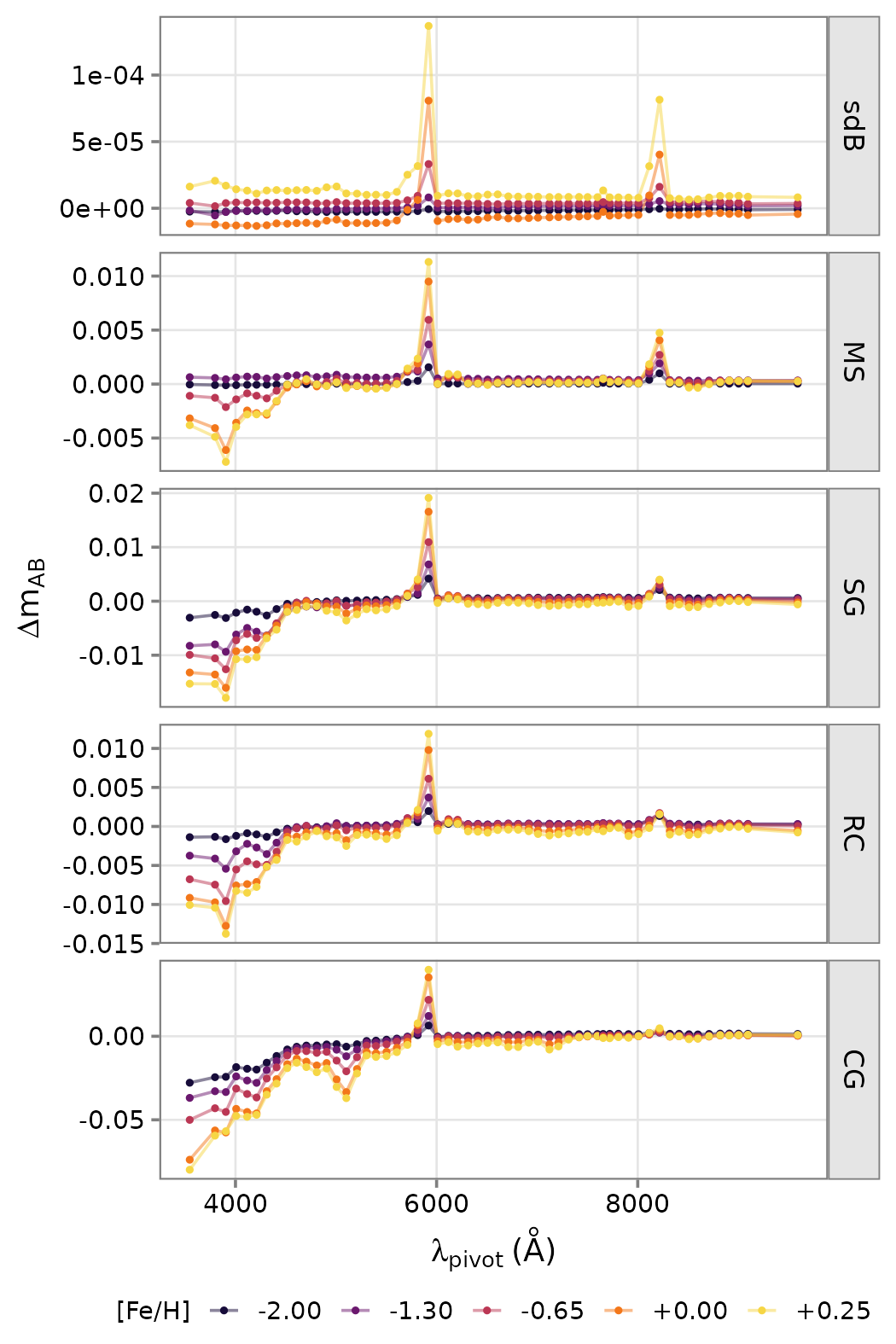}

}

\caption{\label{fig-sodium}The same as Fig. \ref{fig-carbon} for sodium abundance variations. Despite the prominent Na D doublet, the photometric signal remains weak. 
}

\end{figure}

\emph{Sodium.} Despite the prominence of the Na I D doublet ($\lambda$
5890, $\lambda$ 5896 $\mathring{\mathrm{A}}$) as a classical stellar
spectroscopic diagnostic, sodium abundance variations produce weak
photometric signatures in J-PAS filters (Figure~\ref{fig-sodium}). The
largest signal, $|\Delta m_{\mathrm{AB}}| \approx 0.08$\,mag, appears in the
bluest bands of metal-rich cool giants, below our detectability threshold.
The Na\,D feature itself is visible in the sensitivity curves, at a few
hundredths of a magnitude. J-PAS photometry alone is therefore unlikely to
constrain sodium abundances.
This contrasts with the non-negligible response of the Na\,D
spectroscopic index to the sodium enhancement of second-generation globular
cluster stars found by \citet{branco+24}, with a grid computed with the same
codes. The difference lies in the bandpass rather than in the physics: the
index isolates the doublet within about 30\,\AA, whereas in a J-PAS filter
($\sim$145\,\AA\ wide) its signal is diluted by the surrounding continuum.

\phantomsection\label{cell-fig-sodium}

\begin{figure}[htbp]

\centering{

\includegraphics[width=1\linewidth,height=\textheight,keepaspectratio]{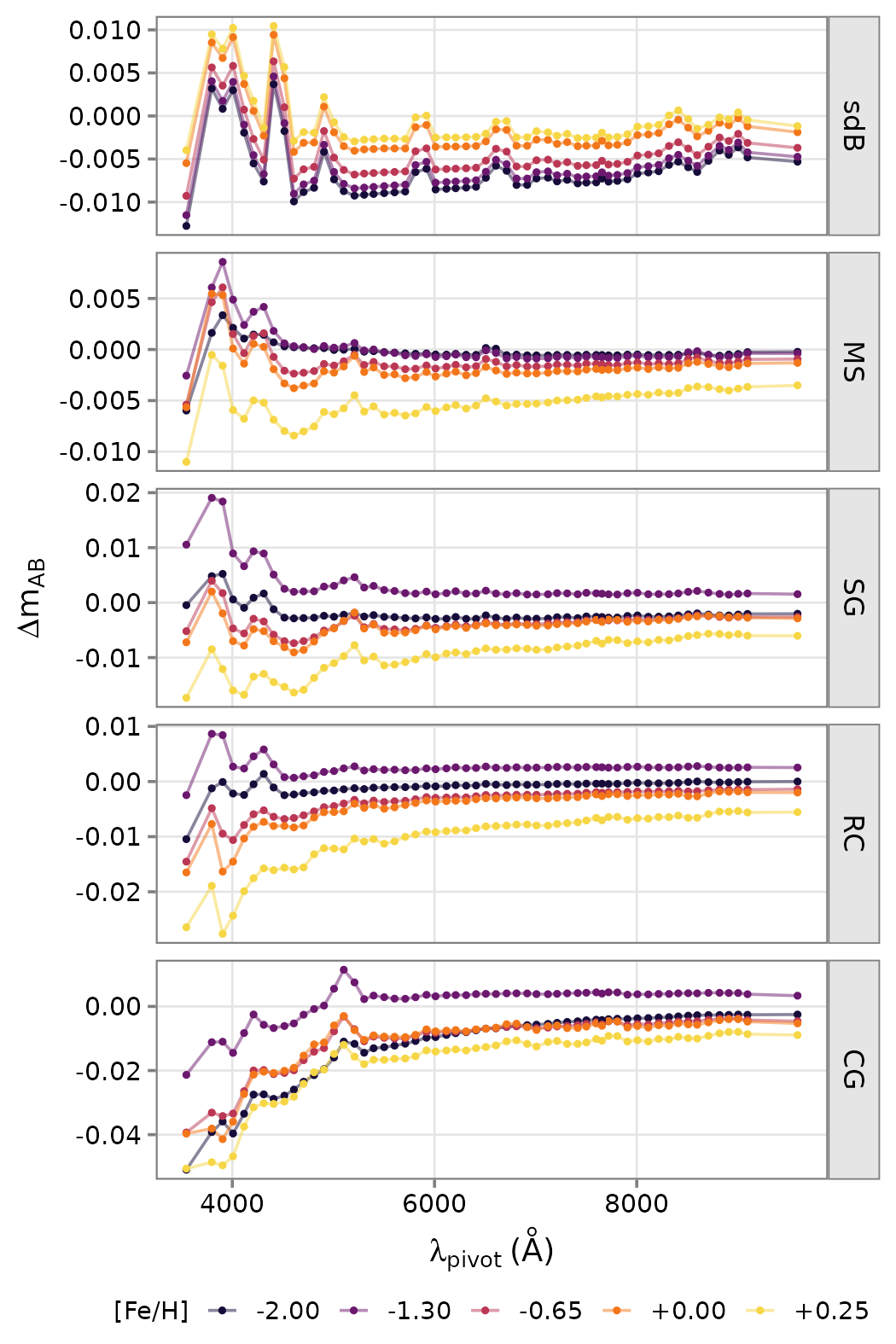}

}

\caption{\label{fig-helium}The same as Fig. \ref{fig-carbon} for helium abundance variations. {Helium acts through continuum opacity and atmospheric structure, producing weak signals that are strongest in the blue.} 
}

\end{figure}

\emph{Helium.} Helium abundance variations affect stellar photometry
{through continuum opacity and atmospheric structure} rather than discrete
absorption features, as expected given helium's lack of transitions in
the optical wavelength regime (Figure~\ref{fig-helium}). The largest
signal, $|\Delta m_{\mathrm{AB}}| \approx 0.05$\,mag, appears in the bluest bands
of cool giants and decreases towards the red; in the other stellar types it
remains at most a few hundredths of a magnitude. The effect of helium therefore stays below
our detectability threshold, and J-PAS photometry alone is unlikely to
constrain photospheric helium.
This agrees with literature: \citet{sbordone+11} found helium variations
up to $Y = 0.40$ to be largely irrelevant for the atmospheric structure and
emergent flux of globular cluster stars between 300 and 1000\,nm, and;
\citet{melendez+10} found a 10\% increase in helium to change the Str\"omgren c1
index of solar twins by less than 0.001\,mag. In globular
clusters, helium leaves its photometric imprint through the stellar interior,
shifting luminosity and $T_\mathrm{eff}$ along the colour--magnitude diagram, which is how helium spreads are measured photometrically \citep[e.g.][]{norris04, dantona+05, piotto+07, milone+12, milone+18};
our test, made at fixed $T_\mathrm{eff}$ and $\log g$, isolates the
atmospheric effect and is by construction blind to that channel.

\phantomsection\label{cell-fig-helium}

\subsubsection{Summary of chemical
detectability}\label{summary-of-chemical-detectability}

The analysis above establishes clear expectations for chemical abundance
measurements with J-PAS: 

\begin{itemize}
\item Carbon and calcium emerge as the most reliably measurable elements, with robust photometric signatures
($\Delta m_{\mathrm{AB}} \gg 0.1$ mag) across most evolutionary phases
and metallicities in our general regime ([Fe/H] $\geq$ --2.0);
\item Nitrogen, oxygen, and magnesium occupy an intermediate tier: detectable, but with caveats regarding stellar type and physical
interpretation (oxygen and magnesium signals contain substantial
contributions from indirect effects on molecular equilibrium and
continuum opacity, rather than solely from direct
spectroscopic features), and;
\item Sodium and helium remain below the detectability threshold for
all stellar types and metallicities in our grid
($|\Delta m_{\mathrm{AB}}| \lesssim 0.08$\,mag), and are unlikely to be
constrained by J-PAS photometry alone.
\end{itemize}

These findings suggest practical strategies for J-PAS chemical tagging
campaigns. For [C/Fe] and [Ca/Fe], measurements should be
feasible across broad samples spanning diverse evolutionary phases.
[N/Fe], [Mg/Fe], and especially [O/Fe] will require
targeting evolved populations, with cool giants providing the most
favorable conditions. Attempts to measure [Na/Fe] or helium
abundances photometrically should proceed cautiously, perhaps reserving
these for high signal-to-noise subsamples or leveraging other prior
constraints.

An important caveat underlies these detectability
assessments: while multiple elements produce measurable photometric
signatures, their signals are concentrated in the same
blue-wavelength filters ($\lambda \leq 5000 \mathring{\mathrm{A}}$),
creating potential degeneracies between abundance parameters. 
With carbon, nitrogen, oxygen, and magnesium affecting overlapping
filter combinations, disentangling their individual
contributions will require careful multivariate modeling rather than
straightforward color-index measurements. 
This concentration of chemical information into a shared wavelength regime distinguishes photometric abundance determination from high-resolution spectroscopy, where individual features can be isolated and measured independently.

This concentration of signals into overlapping blue bands compounds the measurement-prediction concern raised in the Introduction: ML approaches trained on solar-neighborhood correlations may learn to predict the typical bundle of co-occurring abundances rather than measuring each element independently.
Translating the detectability established here into robust inverse inference for individual stellar abundances will require careful treatment of these degeneracies and priors.

\subsection{Looking for Carbon-Enhanced Metal Poor
stars}\label{sec-cemp}

Measuring chemistry in the lowest metallicity regime is traditionally challenging, as broad \emph{u} filters lose sensitivity to metallicity \citep[e.g.][]{ivezic+08}. Narrow-band filters improve the situation, as \citet{starkenburg+17} demonstrated by successfully identifying low-metallicity stars using $\sim 100\,\mathring{\mathrm{A}}$-wide filters centered in the Ca II H and K absorption features. 
In the low metallicity regime, of particular relevance is the study of carbon-enhanced metal-poor (CEMP) stars and their variations, stars with carbon enhancement ([C/Fe] $\gtrsim +0.7$) that become increasingly common as iron abundance decreases \citep{beers+05, placco+14, arentsen+22}.

\begin{figure*}[htbp]
\includegraphics[width=1\linewidth,height=\textheight,keepaspectratio]{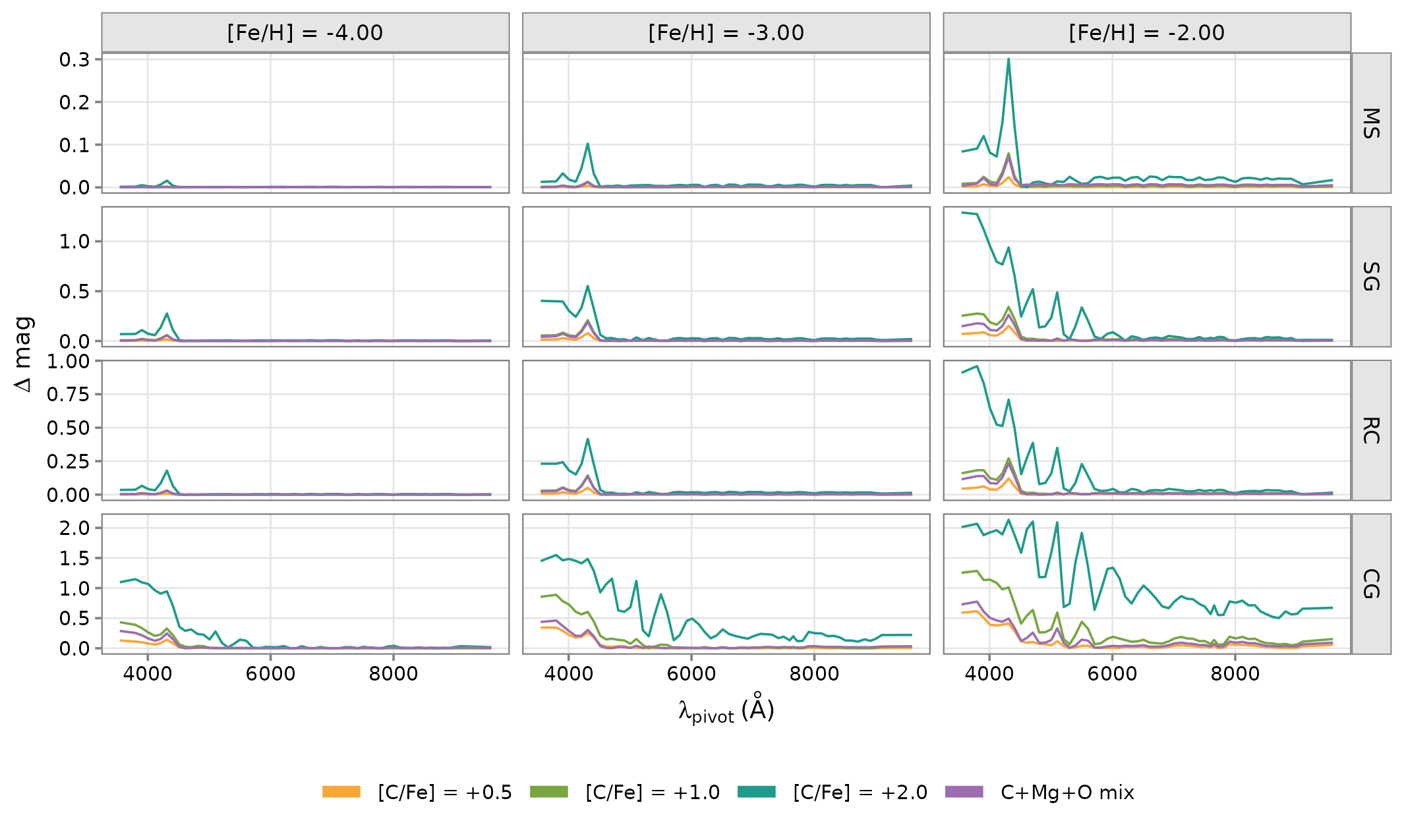}
\caption{\label{fig-deltamag-cemp}{Absolute magnitude differences, relative to the scaled-solar model,} for carbon-enhanced metal-poor stars showing all [C/Fe] levels (+0.5, +1.0, +2.0) and the mixed enhancement (C+Mg+O). The different [C/Fe] levels are shown in different colors, with the mixed enhancement shown separately. The mixed enhancement (C+Mg+O) corresponds to models with an intermediate carbon enhancement plus magnesium and oxygen enhancements typical of halo stars: [C/Fe] = +1.0, [Mg/Fe] = +0.5, [O/Fe] = +0.5.}
\end{figure*}

The photometric effects of carbon enhancement in metal-poor stars are illustrated in Figure~\ref{fig-deltamag-cemp}. The figure shows absolute magnitude differences relative to non-enhanced models, faceted by [Fe/H] (columns) and evolutionary stage (rows), with different colors representing the carbon enhancement levels available in our grid. 
The effect of carbon in J-PAS filters is substantial, reaching $\Delta m_{\mathrm{AB}} > 1.0$ mag in some cases. 
At our lowest iron abundance ([Fe/H] = --4.0), the blue filters show signals ranging from $\Delta m_{\mathrm{AB}} \sim 0.3$ mag in sub-giants to $\sim 1.1$ mag in cool giants.

However, interpreting these carbon signals in the context of real stellar populations requires care. 
Our grid was designed with independent abundance variations (each element varied in isolation) to test detectability without assuming particular chemical mixtures. 
In reality, halo stars exhibit correlated abundance patterns, particularly $\alpha$-enhancement accompanying low metallicity. 
To assess how these correlations affect carbon detectability, we computed an additional set of models with simultaneous enhancements typical of halo stars: [C/Fe] = +1.0, [Mg/Fe] = +0.5, [O/Fe] = +0.5 (shown as ``C+Mg+O" in Figure~\ref{fig-deltamag-cemp}). 

Comparison of the pure carbon enhancement ([C/Fe] = +1.0) with the mixed enhancement reveals that enhancing magnesium and oxygen reduces carbon's photometric impact. 
Magnesium and oxygen affect continuum opacity through electron donation, while oxygen influences molecular equilibrium, both redistributing flux in ways that partially counteract carbon's blue-band depletion. 
The implication is that our [C/Fe] = +2.0 predictions (computed without accompanying $\alpha$-enhancement) likely represent upper limits on the photometric signal. 
Real CEMP stars at [Fe/H] = --4.0 with [C/Fe] = +2.0 and typical halo $\alpha$-enhancement would show somewhat smaller magnitude variations than predicted by the pure carbon models.

A further complication emerges from degeneracies in the photometric signal. 
Examining Figure~\ref{fig-deltamag-cemp} reveals that $\Delta m_{\mathrm{AB}}$ can be nearly identical for different combinations of [C/Fe] and [Fe/H]. 
For example, in subgiants, a star with [C/Fe] = +2.0 at [Fe/H] = --4.0 produces essentially the same magnitude variation as a star with [C/Fe] = +1.0 at [Fe/H] = --2.0. 
This [C/Fe]--[Fe/H] degeneracy represents a fundamental challenge for photometric CEMP identification: genuinely extreme carbon enhancement at very low metallicity can be photometrically indistinguishable from moderate enhancement at higher (though still metal-poor) metallicity.

These physical insights provide context for understanding the observational challenges encountered in photometric CEMP surveys. 
\citet{placco+22} used S-PLUS photometry to select metal-poor star candidates, successfully identifying stars with [Fe/H] $\leq -2.0$ at an 83\% success rate. 
However, stars with [Fe/H] $\leq -3.0$ proved to be more elusive, representing only 15\% of the photometrically selected sample. 
Spectroscopic follow-up revealed one star with [Fe/H] $< -4$ and another at [Fe/H] $< -3$, but the overall yield of extremely metal-poor CEMP stars remained low \citep{placco+21, placco+23}.
The [C/Fe]--[Fe/H] degeneracy identified above likely contributed substantially to these difficulties: photometric selection cannot cleanly separate extremely carbon-enhanced stars at [Fe/H] = --4.0 from moderately enhanced stars at [Fe/H] = --2.0.
A direct observational illustration of this effect is provided by \citet{placco+25}: the CEMP star J0433$-$5548, selected from narrow-band Ca\,\textsc{ii}\,HK photometry with a photometric metallicity of [Fe/H] = --3.36, turned out to have a spectroscopic metallicity of [Fe/H] = --4.12, with [C/Fe] = $+$1.73; the discrepancy is attributed to its high carbon abundance biasing the photometric estimate (see their Figures~6 and~7).

\begin{figure*}[htbp]
\includegraphics[width=1\linewidth,height=\textheight,keepaspectratio]{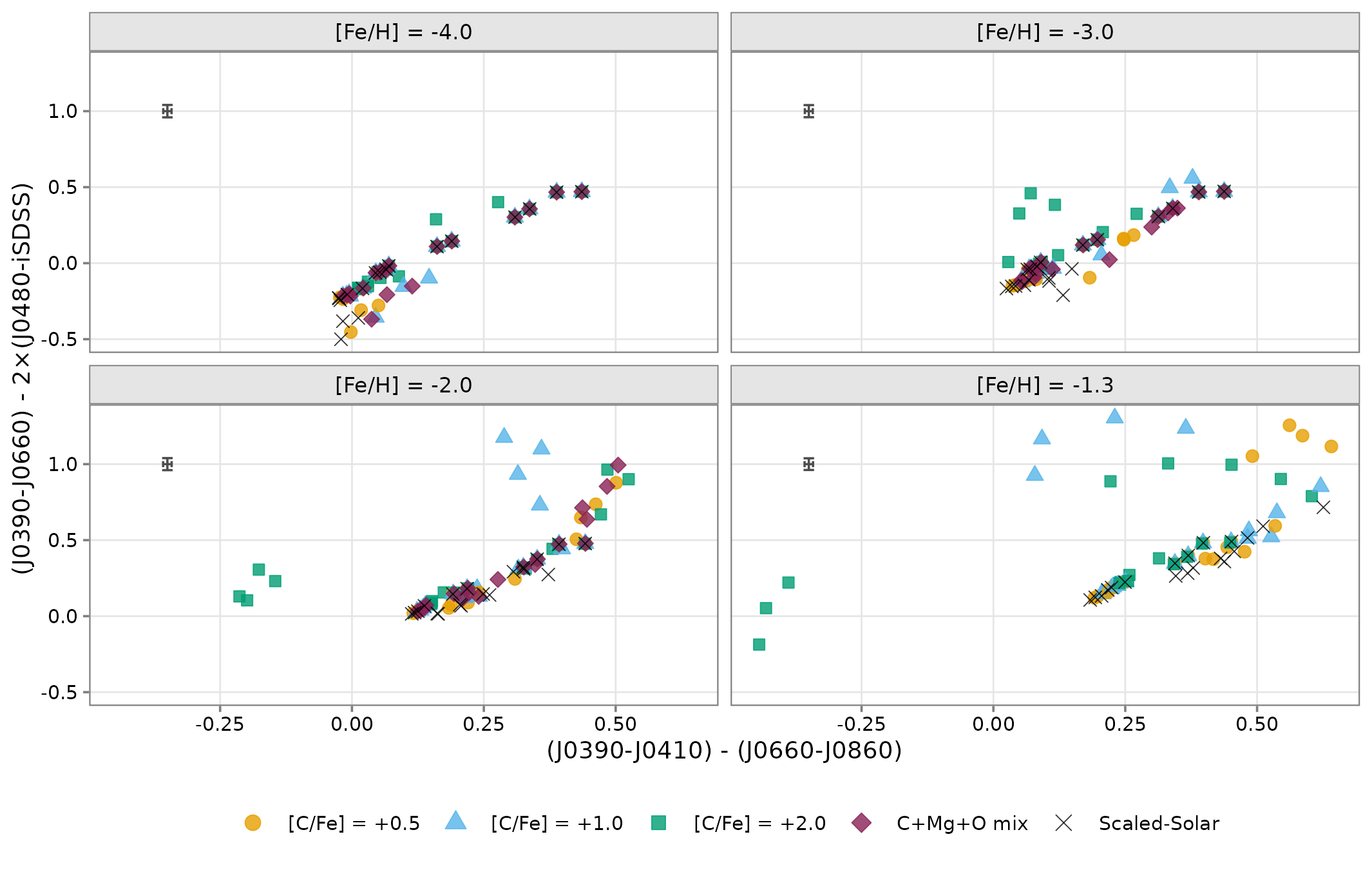}
\caption{\label{fig-placco22-plane}Color-color plane inspired by \citet{placco+22} showing CEMP stars. Different [C/Fe] enhancement levels are shown as colored points and different symbols as indicated in the legend. The cross in the upper left indicates the typical observational errors.}
\end{figure*}

To explore this further, we examine in Figure~\ref{fig-placco22-plane} a color space similar to that investigated in \citet{placco+22}, selecting J-PAS filters with pivot wavelengths closest to the original S-PLUS filters: $(J0390-J0410) - (J0660-J0860)$ versus $(J0390-J0660) - 2 \times (J0480-iSDSS)$. 
Our models show that stars with [Fe/H] $\leq -3.0$ are expected at pseudo-colors $J0390-J0660 - 2 \times (J0480-iSDSS)$ (y-axis) bluer than $\sim$0.5, though they mix with some higher-metallicity stars. 

The behavior of carbon enhancement in this color space is non-monotonic, revealing both capabilities and limitations. For stars with [Fe/H] = --1.3, those with [C/Fe] $> +1.0$ are reasonably detached from the non-CEMP stellar locus. 
However, this separation disappears for [Fe/H] $\leq -3.0$, where all carbon enhancement levels crowd into a similar region. 
In fact, at this lowest metallicity regime, higher carbon abundance drives the pseudo-color $(J0390-J0660) - 2 \times (J0480-iSDSS)$ redder, counteracting the blueward shift produced by decreasing [Fe/H]. 
This confirms that the y-axis pseudo-color responds primarily to total metallicity rather than cleanly separating iron from carbon abundance.

Interestingly, at the [Fe/H] = --4.0 sample, the most photometrically isolated group in this color space is  dominated by scaled-solar and typical halo stars, explaining the successful photometric identification of extremely metal-poor non-CEMP stars such as the [Fe/H] $< -4$ object in \citet{placco+21}. 
At the same time, it outlines that this color space is insufficient to isolate CEMP stars without contamination from higher metallicities.

The grid has a gap at the edge of this regime: the models at $T_\mathrm{eff} = 4\,000$\,K, $\log g \geq 3.5$ and $\mathrm{[Fe/H]} \leq -1.3$ did not converge (Appendix~\ref{sec-appendix-grid}). None of the proxy stars of Fig.~\ref{fig-deltamag-cemp} falls in this gap, so the degeneracy discussed above is unaffected, but cool metal-poor dwarfs and subgiants are not covered by the present analysis, and the region of Fig.~\ref{fig-placco22-plane} they would occupy is not characterised.

Breaking the [C/Fe]--[Fe/H] degeneracy will require information beyond a single pseudo-colour. Gaia parallaxes \citep{gaia+23} constrain luminosity and surface gravity \citep[e.g.][]{andrae+23}, and therefore the evolutionary stage on which the size of the carbon signal depends (Fig.~\ref{fig-deltamag-cemp}). Colours across the CH G band and across the Ca\,\textsc{ii} H\&K lines respond in different proportions to carbon and to metallicity, so a multivariate fit to several such colours may constrain the two separately, as done for S-PLUS, J-PLUS and Gaia XP data \citep{whitten+21, yang+22, fallows+24}; whether the J-PAS uncertainties allow this will be tested in the inference work that follows this paper. Finally, J-PAS can pre-select candidates for low-resolution spectroscopic follow-up, the established route to confirm CEMP stars \citep[e.g.][]{placco+22, placco+25}.

\section{Conclusions}\label{sec-conclusions}

We have presented a comprehensive synthetic stellar grid designed to quantify the detectability of J-PAS narrow-band photometry to chemical
abundance variations in stellar photospheres. 
Our grid comprises {4\,268} model atmospheres and synthetic spectra spanning effective temperatures from
4\,000 to 50\,000 K, surface gravities from 0.5 to 4.5 dex, and
metallicities from [Fe/H] $= -4.0$ to $+0.25$ dex. 
We modeled abundance variations of eight elements (He, C, N, O, Na, Mg, Ca, Fe) independently, enabling applications to studies of chemically diverse resolved stellar populations, such as globular cluster multiple populations, accreted halo stars, and carbon-enhanced metal-poor stars (Section \ref{sec-method}).

The synthetic grid has been validated through color-color comparison with J-PLUS DR3 observations.
The models reproduce observations with high fidelity across broad-band color-color projections, successfully tracing the stellar locus within the parameter space covered. 
The models do not cover the red extension of the locus populated by cool M dwarfs, a regime in which the molecular opacities of \texttt{ATLAS12} are incomplete.

Regarding atmospheric parameters, we find that J-PAS colors provide excellent
constraints on effective temperature, with the J0660-J0910 color
achieving $R^2 = 0.994$ in predicting $\log_{10}(T_{\mathrm{eff}})$
through an exponential relationship. We provide a parametric calibration
suitable for a first-order temperature determination valid for $-0.62 \leq (\mathrm{J0660}-\mathrm{J0910}) \leq +0.35$\,mag, i.e. $5000 \lesssim T_{\mathrm{eff}} \lesssim 40\,000$\,K.
Surface gravity shows a moderate correlation with specific color
combinations (J0460-J0510), while metallicity determination requires
multi-color approaches given the lack of a strong single-color
sensitivity. These rankings are robust to resampling the grid and to removing entire nodes; the metallicity ranking is the most loosely held, its lead shared among colours over physically distinct indicators (the Mg\,b and Fe region, Ca\,\textsc{ii} H\&K and the Ca\,\textsc{ii} infrared triplet), which reinforces the need for multivariate approaches.

Our analysis of the filters' sensitivity to elemental abundances establishes, for the first time in the J-PAS photometric system, clear detectability tiers. 
Carbon and calcium emerge
as the most reliably measurable elements, producing robust photometric
signatures ($\Delta m_{\mathrm{AB}} \gg 0.1$ mag) across most
evolutionary phases through their strong molecular bands (CH, CN, CO)
and resonance lines (Ca II H\&K), respectively. 
Nitrogen, oxygen, and magnesium occupy an intermediate tier, detectable in cool evolved stars but with important caveats: nitrogen and magnesium require targeting subgiants and giants, while oxygen is strongest in cool giants, where molecular opacity dominates, and reaches the threshold in subgiants and red clump stars at high metallicity. 
Sodium and helium remain below our detectability threshold, with $|\Delta m_{\mathrm{AB}}| \lesssim 0.08$\,mag.
Qualitatively, these tiers agree with previous studies in other photometric systems.

The strong carbon sensitivity in blue
bands ($\Delta m_{\mathrm{AB}}$ reaching $\sim$1 mag in cool
giants) makes J-PAS a powerful tool for CEMP pre-selection for spectroscopic follow-up.
Our models demonstrate predictive power by explaining observational puzzles:
our predictions reveal a fundamental [C/Fe]--[Fe/H] degeneracy in narrow-band photometry where extreme carbon enhancement at very low metallicity ([C/Fe] = +2.0 at [Fe/H] = $-4.0$) produces photometric signatures nearly indistinguishable from moderate enhancement at higher metallicity ([C/Fe] = +1.0 at [Fe/H] = $-2.0$). 
This degeneracy explains the observational challenges encountered in narrow-band photometric CEMP surveys, where stars selected as [Fe/H] $\leq -3.0$ candidates showed lower spectroscopic confirmation rates and where individual CEMP stars exhibited systematic photometric metallicity underestimates attributable to their high carbon abundances. 
The models thus not only match observed stellar distributions but also clarify \emph{why} previous broad-band and narrow-band photometric searches struggled to cleanly isolate the most metal-poor carbon-enhanced population---a validation through explanatory power rather than mere empirical agreement (Section \ref{sec-cemp}).

Chemical signals concentrate in J-PAS's bluest filters ($\lambda \lesssim 5000\,\mathring{\mathrm{A}}$), where carbon, nitrogen, oxygen, and magnesium all affect overlapping filter combinations.
Disentangling individual contributions will require multivariate modeling, and the degeneracies compound the measurement-prediction concern discussed in Section~\ref{introduction}: ML approaches trained on solar-neighborhood correlations risk learning the typical bundle of co-occurring abundances rather than measuring each element independently (Section~\ref{sec-general-metallicity-regime}).

This work establishes the theoretical foundation for photometric chemical tagging with J-PAS.
We quantify detectability through forward modeling --- what photometric signals exist in principle --- demonstrating that genuine chemical information is encoded in J-PAS photometry despite the degeneracies identified above.
Translating these detectability findings into robust abundance measurements requires inversion frameworks tailored to specific science cases, e.g. globular cluster multiple populations, halo stars, and carbon-enhanced metal-poor samples, each bringing different prior knowledge about chemical correlations that informs how to disentangle the correlated signals in J-PAS's blue filters.

The combination of J-PAS's quasi-spectroscopic capabilities with large-area coverage positions the survey as a powerful tool for (extra)galactic archaeology, bridging the gap between traditional broad-band photometry and high-resolution spectroscopy.

\subsection{Data Availability}\label{data-availability}

Observed data used in this work can be obtained at \url{https://archive.cefca.es/catalogues/}. 
Stellar models and pre-tabulated synthetic photometry can be obtained at \url{https://specmodels.iag.usp.br/}, and archived at Zenodo as \texttt{jpas\_stars\_2026.11} (doi:10.5281/zenodo.25063544). 
The spectra are provided between 3000 and 10\,998\,\AA, tabulated in 1\,\AA\ steps, each value being the mean of the native \texttt{SYNTHE} flux samples within that interval. 
The codes used to generate the models are available at \url{https://wwwuser.oats.inaf.it/castelli/} and \url{http://kurucz.harvard.edu/}.

\subsection{Acknowledgements}\label{acknowledgements}

PC is much grateful to Soren Larsen for kindly providing the CN line
list repacked in SYNTHE format. PC acknowledges financial support from
Conselho Nacional de Desenvolvimento Científico e Tecnológico (CNPq)
under grant 308715/2025-0 and from Fundação de Amparo à Pesquisa do
Estado de São Paulo (FAPESP) process number 2021/08813-7. \emph{AI
transparency:} PC collaborated with Claude AI (Anthropic) throughout this
project on conceptual development, code implementation, and iterative
manuscript writing. 
AE acknowledges the financial support from the Spanish Ministry of Science and Innovation and the European Union - NextGenerationEU through the Recovery and Resilience Facility project ICTS-MRR-2021-03-CEFCA.
This research has made use of the
\href{https://svo.cab.inta-csic.es}{Spanish Virtual Observatory}
(project funded by MCIN/AEI/10.13039/501100011033/ through grant
PID2020-112949GB-I00).
This research has partially funded by MICIU/AEI/10.13039/501100011033/ through grant PID2023-146210NB-I00.
S.D. acknowledges CNPq/MCTI for grant 306859/2022-0 and FAPERJ for grant 210.688/2024.
A.dP acknowledge financial support from the \emph{Severo Ochoa} grant CEX2021-001131-S (MICIU/AEI/10.13039/501100011033) and from MICIU project  PID2024-155572NB-C22 (MICIU/AEI/10.13039/501100011033, FEDER, EU), the RyC-MAX grant 20245MAX008 (CSIC), the grant CNS2025-166660, and the Ram\'on y Cajal fellowship RYC2022-038448-I (MICIU/AEI/10.13039/501100011033, co-funded by the European Social Fund Plus).
 L.A.D.G. acknowledges financial support from the State Agency for Research of the Spanish MCIU through 'Center of Excellence Severo Ochoa' award to the Instituto de Astrofísica de Andalucía (CEX2021-001131-S) funded by MCIN/AEI/10.13039/501100011033 and to PID2022-141755NB-I00.

\textbf{ORCID iDs:} PRTC (0000-0003-1846-4826); AE (0000-0003-3656-5524); CLS (0000-0002-5743-3160); VMP (0000-0003-4479-1265); FJ-E (0000-0002-6985-9476); ALCS (0000-0003-3220-0165); EMP (0000-0001-6987-1531); SD (0000-0001-9205-2307); TAP (0000-0002-8139-7278); BA (0000-0001-5261-4336); AdP (0000-0003-4922-5131);
IB (0000-0002-3764-5780).

This paper has gone through internal review by the J-PAS collaboration.
Based on observations made with the JST/T250 telescope and JPCam at the Observatorio Astrofísico de Javalambre (OAJ), in Teruel, owned, managed, and operated by the Centro de Estudios de Física del Cosmos de Aragón (CEFCA). We acknowledge the OAJ Data Processing and Archiving Unit (UPAD) for reducing and calibrating the OAJ data used in this work.
Funding for the J-PAS Project has been provided by the Governments of Spain and Aragón through the Fondo de Inversión de Teruel, European FEDER funding, and the Spanish Ministry of Science, Innovation and Universities, and by the Brazilian agencies FINEP, FAPESP, FAPERJ, and by the National Observatory of Brazil. Additional funding was also provided by the Tartu Observatory and by the J-PAS Chinese Astronomical Consortium.

\bibliographystyle{mnras}
\bibliography{references.bib}

\begin{appendix}

\section{Details of the grid computation}\label{sec-appendix-grid}

\emph{Geometry:} The grid contains 4\,268 models in a regular, fully-crossed lattice in three continuous dimensions --- $T_\mathrm{eff}$
(22 nodes, from 4\,000 to 50\,000\,K), $\log g$ (5 nodes, 0.5 to 4.5) and
$\mathrm{[Fe/H]}$ (7 nodes, $-4.0$ to $+0.25$) --- giving {334} occupied baseline nodes. The ($T_\mathrm{eff}$, $\log g$) plane is populated along the regions
occupied by real stars (Section \ref{coverage-of-the-atmospheric-parameters}).
At each of the nodes ($T_\mathrm{eff}$, $\log g$, [Fe/H]) sits a set of abundance variations computed one element at a time, as per Table \ref{tbl-chemistry}. 
With the single exception of the deliberate carbon-enhanced mixture
used for the analysis of the CEMP regime, no model in the grid varies two elements
simultaneously. The sampled manifold is therefore three-dimensional and
continuous, with a categorical factor attached at every node, and the mean
spacing along the dimension that dominates the colours ($T_\mathrm{eff}$) is
1000\,K over most of the range.

\emph{Convergence:} Each new model starts from an input model atmosphere with similar atmospheric parameters and runs for 45 iterations. A model is considered converged when, between consecutive iterations, the difference in the flux and in the derivative flux in each layer is less than 1\% and 10\%, respectively \citep{ATLAS_LINUX}. 
Following \citet{meszaros+12}, we also accept models with at most one non-convergent layer in depths where optical and infrared lines are produced ($-5 \leq \log \tau_\mathrm{ross} \leq 0$). 

A small number of cells are empty because the corresponding models did not satisfy these criteria (284 of the 4552 models of the intended design). 
Most of the failures fall in two corners of the grid. 
The first is the hot, metal-rich corner, $T_\mathrm{eff} \geq 35\,000$\,K and $\mathrm{[Fe/H]} \geq -0.65$, where radiation pressure drives a divergence in the deep layers. 
The second is the cool, metal-poor edge, $T_\mathrm{eff} = 4\,000$\,K, $\mathrm{[Fe/H]} \leq -1.3$ and $\log g \geq 3.5$, which affects dwarfs and subgiants but no giants. 
The remaining failures are isolated. 
The convergence iterative scheme can also settle into different self-consistent solutions depending on the starting model, measured to be within 0.5\% in the integrated optical flux wherever the abundance change itself is negligible (sodium and helium pairs).
To keep the differential quantities used in this work free of this effect, the pairs for each abundance variation are computed from the same starting atmosphere. 
The convergence-related uncertainty then cancels in each $\Delta m_{AB}$, leaving a systematic floor below 0.01\,mag.

\emph{CN line list.} The CN line list adopted in this work is based on the data of \citet{brooke+14}. The version available at the Kurucz website contains an error in the conversion of the original $f$-values to $\log gf$ values, reported by \citet{larsen+22}. According to S. Larsen (priv. comm.), who also provided the corrected list repacked in \texttt{SYNTHE} format, the statistical weights had been computed with $g = J+1$ instead of the correct $g = 2J+1$, which affected the $\log gf$ values of all CN transitions. R. Kurucz confirmed the error as a typo in the conversion code.

\emph{One-dimensional LTE models.} The model atmospheres are static, plane-parallel and in local thermodynamic equilibrium (Section~\ref{sec-method}). These assumptions are adequate for most of the parameter space covered here, with two regions to keep in mind. Three-dimensional effects on photometric colours are typically below 0.03\,mag, but can reach $\approx$0.2\,mag in the $U$ and $u$ bands for the coolest giants on the upper red giant branch at solar metallicity, decreasing towards longer wavelengths and higher temperatures \citep{kucinskas+18}; our coolest giants (4000\,K, $\log g = 1.5$) lie at the edge of this regime. In hot stars, LTE and NLTE model atmospheres produce very similar optical spectral energy distributions between 15\,000 and 35\,000\,K, while the hydrogen and helium lines are affected by NLTE above about 22\,000\,K \citep{przybilla+11}; for the hottest, lowest-gravity models, as for hot subdwarfs, NLTE computations are preferable \citep[e.g.][]{pacheco+21}. The close reproduction of the observed stellar locus (Section~\ref{sec-stellar-loci}) suggests that these effects are modest at the level of our analysis, and none of our conclusions on abundance sensitivity rests on the hot models.

\section{Chemical elements beyond iron considered in the model grid}\label{sec-appendix-chemistry}

This appendix provides detailed discussions of the astrophysical context
for each element modeled in our grid. 

Table~\ref{tbl-r2-metric} summarizes the top three J-PAS colors showing the highest sensitivity ($R^2$ metric) to each element's abundance
variations, complementing patterns discussed
in the main text. For each element, $R^2$ was computed using only the
subset of models in which that element's abundance was varied, isolating
its photometric signal from other sources of variation. The sensitivity
of J-PAS colors to the atmospheric parameters $T_\mathrm{eff}$,
$\log g$, and $\mathrm{[Fe/H]}$ is discussed in Sect.~\ref{sec-atmpars} and is not
repeated here. All values use the general metallicity regime
($\mathrm{[Fe/H]} \geq -2$, excluding CEMP mixtures).
The last column reports how often the first-ranked colour is
recovered when the analysis is repeated on random subsets of the grid
(Appendix~\ref{sec-appendix-robustness}). The $R^2$ values of the leading
colours are close for all elements, so this frequency is the more informative
quantity: for calcium and oxygen the first-ranked colour is recovered in every
replicate, whereas for sodium the first two colours differ by $\Delta R^2 =
0.0004$ and are effectively indistinguishable. A low frequency indicates that
several colours carry comparable information, not that the element is
undetectable --- detectability is quantified by $\Delta m_{AB}$ in the main
text.

\begin{table*}
\caption{\label{tbl-r2-metric}Top three J-PAS colors with highest $R^2$
values for each chemical element, with the $R^2$ metric reported inside
parentheses. $R^2$ quantifies how well a single colour predicts the abundance
of that element \emph{within its own subset of models}; it is therefore a
measure of how well that element's signal is isolated by one colour, and is
\emph{not} comparable between elements. The overall detectability ranking of
the elements is given by $\Delta m_{AB}$ in Sect.~\ref{sec-general-metallicity-regime},
which orders them differently. The last column gives the fraction of
resampling replicates in which the first-ranked colour is recovered, at 90\%
retention (Appendix~\ref{sec-appendix-robustness}); low values indicate that the top
colours are not meaningfully separated rather than that the element's signal
is absent.}
\centering
\begin{tabular}{lllll}
\hline
Element & 1st color & 2nd color & 3rd color & selected\\
\hline
Helium & J0590-J0600 (0.0315) & J0430-J0440 (0.0305) & J0480-J0490 (0.0211) & 52\% \\
Carbon & J0770-J0790 (0.0849) & J0780-J0790 (0.0829) & J0780-J0800 (0.0773) & 52\% \\
Nitrogen & J0780-J0790 (0.0581) & J0830-J0840 (0.0541) & J0830-J0850 (0.0460) & 88\% \\
Oxygen & J0780-J0790 (0.0711) & J0770-J0790 (0.0575) & J0780-J0800 (0.0555) & 100\% \\
Sodium & J0820-J0830 (0.0131) & J0590-J0620 (0.0127) & J0580-J0590 (0.0109) & 53\% \\
Magnesium & {J0500-J0510 (0.0289)} & {J0510-J0520 (0.0255)} & {J0490-J0510 (0.0212)} & {90\%} \\
Calcium & {J0840-J0850 (0.1159)} & {J0378-J0390 (0.0857)} & {J0840-J0860 (0.0713)} & 100\% \\
\hline
\end{tabular}
\end{table*}

\subsection{Helium}\label{helium}

Helium abundance variations are commonly parametrized in stellar models
through helium-enrichment laws of the form $\Delta Y / \Delta Z$,
reflecting the chemical evolution of the interstellar medium. 
However, such relations are inappropriate for modeling photospheric abundances.
Stellar photospheres experience a substantial helium abundance
modifications through processes, including gravitational settling and
atomic diffusion \citep[e.g.,][]{chaboyer+92}, rotational mixing and
meridional circulation \citep[e.g.,][]{sweigart97, zahn92}, radiative
levitation \citep{dotter+17}, and chemical pollution from asymptotic
giant branch ejecta in globular clusters \citep{dantona+02}. These
processes can deplete or enrich surface helium independently of the
star's birth metallicity, breaking any simple $\Delta Y / \Delta Z$
correlation.
Empirical measurements support this picture: asteroseismology studies
measure photospheric helium mass fractions ranging from $Y \sim 0.19$ to
$0.33$ in field stars \citep{verma+19a}, with theoretical models
predicting total surface depletion in certain evolutionary phases
\citep{verma+19b}. Given this broad observed range and the physics
governing photospheric abundances, adopting any metallicity-dependent helium law would introduce an artificial degeneracy in our sensitivity
analysis. We therefore model two helium abundances, $Y = 0.15$ and
$0.35$, deliberately bracketing the observed photospheric range, applied
independently across all metallicities.
The range is intentionally generous: its upper end matches the most
helium-rich populations of Galactic globular clusters, where the internal
helium variation exceeds $\Delta Y = 0.10$ \citep{milone+18}; see \citet{milone+22} for a review, and \citet{clontz+25} for the dependence of helium enrichment on metallicity in $\omega$\,Cen; its lower end,
below the primordial value, represents photospheres depleted by gravitational
settling. A generous range also makes our helium result conservative: helium
remains below the detectability threshold across it (Sect.~\ref{sec-general-metallicity-regime}),
so more moderate variations would produce smaller signals still. This choice isolates the photometric sensitivity to
helium variations without conflating it with metallicity effects, and
reflects the real diversity of surface helium abundances found in
stellar populations such as globular cluster multiple populations.

\subsection{Carbon}\label{carbon}

Carbon abundance variations in stars arise from multiple physical
processes spanning stellar evolution and chemical pollution. During
evolution along the red giant branch, C and N are expected to be
anticorrelated after the first dredge-up \citep{sneden+91}, but
observations---particularly in globular clusters---reveal stronger depletion
than standard predictions, indicating non-standard (extra) mixing
processes \citep{cohen+02, weiss_charbonnel04proc, lagarde+19}.
Spectroscopic studies of multiple stellar populations in globular
clusters consistently find carbon depletion accompanied by nitrogen
enhancement \citep{carretta+09a, pancino+10, martell+11}. In the general
metallicity regime ([Fe/H] $\geq -2.0$, Table~\ref{tbl-chemistry}), we
modeled [C/Fe] = $-0.3$ and $+0.5$ dex, spanning the range measured in
J-PLUS field stars \citep{yang+22}.
At lower metallicities, a distinct population emerges: carbon-enhanced
metal-poor (CEMP) stars, reaching [C/Fe] $\approx +2.0$ dex
\citep{beers+05, lee+13}. These ancient halo stars preserve chemical
signatures from the early universe and likely formed through mass
transfer from AGB companions or accretion of carbon-rich material. We
therefore extended the grid to [C/Fe] = $+1.0, +2.0$ dex at
[Fe/H] $\leq -2.0$ to enable CEMP identification (see
Section~\ref{sec-cemp}).

\subsection{Nitrogen}\label{nitrogen}

Nitrogen abundance patterns in stars are intimately linked to carbon
through mixing processes during stellar evolution. The C-N
anticorrelation established during first dredge-up \citep{sneden+91} is
further enhanced by non-standard (extra) mixing along the red giant
branch, with observations showing N depletion between the RGB tip and
horizontal branch phases \citep{masseron+17}. This evolutionary
processing, combined with chemical pollution in globular clusters,
produces the wide range of observed [N/Fe] values.
In GC multiple populations, nitrogen serves as a key diagnostic of
second-generation stars, with spectroscopic studies revealing [N/Fe]
spanning $-0.5$ to $+1.2$ dex even within individual clusters
\citep{bastian_lardo18}. 
The N-enhancement typical of second-generation stars has also been detected in field giants beyond GCs, including in the Galactic bulge \citep{schiavon+17}. Studies of J-PLUS field stars
find a narrower range, [N/Fe] = $-0.5$ to $+0.5$ dex \citep{yang+22},
reflecting the dominance of primordial-composition stars in the field.
We adopted [N/Fe] = $-0.5$ as the lower limit \citep{yang+22} and
[N/Fe] = $+1.2$ as the upper limit \citep{coelho+11}, capturing the
extreme N-enhancement seen in GC second-generation populations.

\subsection{Oxygen}\label{oxygen}

Oxygen is the most abundant $\alpha$-element and a dominant opacity
source in stellar atmospheres through its role as an electron donor
affecting H$^-$ opacity and atmospheric structure. 
As a primary product of core-collapse supernovae (Type II), oxygen abundance traces star formation timescales in stellar populations, showing an {[}$\alpha$/Fe{]} enhancement in old, rapidly formed systems. 
Early studies of [O/Fe] in halo and disk giants established the $\alpha$-enhancement pattern
characteristic of rapid star formation in the early Galaxy
\citep{barbuy88, barbuy+89}, with field stars and simple stellar
populations showing oxygen correlated with other $\alpha$-elements (Mg,
Si, Ca) due to their common nucleosynthetic origin. However, this
correlation breaks in globular cluster multiple populations.
The O-Na anticorrelation is a hallmark signature of chemical pollution
in GCs, and the origin of this phenomenon is still uncertain
\citep{bastian_lardo18}. First-generation stars exhibit primordial
[O/Fe] $\sim +0.3$ to $+0.5$ dex (typical $\alpha$-enhancement for
old metal-poor populations), while second-generation stars show
O-depletion down to [O/Fe] $\sim -0.5$ dex accompanied by
Na-enhancement \citep{carretta+05}. We adopted [O/Fe] = $-0.5$ to
$+0.5$ dex to span this observed range, enabling detection of both
primordial and polluted populations.
Despite oxygen and magnesium sharing formation sites and typically
varying in lockstep, we modeled them independently. This choice avoids
imposing solar neighborhood correlations and allows testing whether
J-PAS photometry can disentangle individual $\alpha$-element
contributions---particularly important given that O-Na and Mg-Al
anticorrelations can vary independently in GC populations
\citep{larsen+22}.

\subsection{Sodium}\label{sodium}

Sodium plays a diagnostic role in identifying chemically polluted
stellar populations through the O-Na anticorrelation, one of the most
robust signatures of multiple populations in globular clusters. 
Sodium is produced via the NeNa cycle in hot H-burning, the same high-temperature environment in which the CNO cycle depletes oxygen,
naturally giving rise to the characteristic anticorrelation
\citep{gratton+12}.
In GC first-generation stars with primordial compositions, [Na/Fe]
typically ranges from subsolar to mildly enhanced values ($\sim -0.1$ to
$+0.2$ dex), reflecting the element's production in Type Ia supernovae
and AGB stars at the cluster's formation metallicity. Second-generation
stars exhibit strong Na-enhancement. Large spectroscopic surveys of GCs
reveal [Na/Fe] variations spanning from primordial values to extreme
enhancements: NGC 6752 shows [Na/Fe] ranging from $-0.7$ to $+0.7$
dex \citep{carretta+13a}, while 47 Tucanae and M4 exhibit variations
from $\sim 0.0$ to $+0.9$ dex \citep{carretta+13b}.
We adopted [Na/Fe] = $-0.5$ to $+0.5$ dex, prioritizing
comprehensive coverage of first-generation stars and moderately enhanced
second-generation populations. While this range does not encompass the
most extreme Na-enhanced stars observed in some clusters (which can
reach [Na/Fe] $\sim +0.9$ dex), it captures the bulk of the GC
population and allows us to establish the photometric sensitivity across
the O-Na anticorrelation. 
Future grid extensions to [Na/Fe] $\gtrsim +0.7$ dex would
be valuable for characterizing the most heavily polluted populations.

\subsection{Magnesium}\label{magnesium}

Magnesium is an $\alpha$-element and, alongside oxygen, the purest
tracer of Type II supernova nucleosynthesis among the $\alpha$-elements.
Silicon, calcium, and titanium receive significant contributions from
Type Ia supernovae, but oxygen and magnesium trace predominantly
core-collapse events \citep{kobayashi+20}. The strong Mg I b-triplet at
5167--5184 $\mathring{\mathrm{A}}$ and the Mg2 feature have made
magnesium a key diagnostic in stellar abundance studies and spectral
synthesis work, with extensive calibrations of Mg features as tracers of
both [Fe/H] and [Mg/Fe] variations \citep{barbuy94, barbuy+03}.
In field stars and simple stellar populations, magnesium follows the
canonical $\alpha$-enhancement pattern, correlating tightly with oxygen
due to their shared nucleosynthetic origin. Studies of field stars find
typical [Mg/Fe] ranges from $-0.1$ to $+0.4$ dex \citep{yang+22},
while extragalactic GC surveys measure $-0.3$ to $+0.5$ dex
\citep{larsen+22}.
However, like oxygen and sodium, magnesium abundance can be altered and
shows the Mg-Al anticorrelation observed in some GC multiple
populations, where Mg-depleted, Al-enhanced stars coexist with
primordial-composition stars. The anticorrelation is less ubiquitous
than O-Na, appearing prominently in massive clusters and varying
independently from O-Na variations \citep{carretta+14}. 
Spectroscopic surveys reveal [Mg/Fe] variations spanning $+0.2$ to $+0.6$ dex in
NGC 6752 \citep{bastian_lardo18} and reaching $+0.4$ to $+0.7$ dex in
extreme cases like NGC 2808 and 47 Tucanae \citep{carretta+13b}.
We adopted [Mg/Fe] = $-0.3$ to $+0.5$ dex to span from moderately
depleted (as seen in Mg-poor GC populations) to enhanced (typical
$\alpha$-enhancement in old metal-poor populations). 
As with oxygen (Sect.~\ref{oxygen}), we model Mg independently of other
$\alpha$-elements, since Mg-Al and O-Na anticorrelations can vary
independently in GC populations.

\subsection{Calcium}\label{calcium}

Calcium is an $\alpha$-element, but differs from oxygen and magnesium in
having significant contributions from both Type II and Type Ia
supernovae \citep{kobayashi+20}. This nucleosynthetic complexity makes
calcium a valuable diagnostic: deviations from the canonical
$\alpha$-enhancement pattern can reveal differences in star formation
timescales and Type Ia SNe contributions across stellar populations.
Calcium produces some of the strongest spectral features in stellar
atmospheres. The Ca II H \& K lines at 3933--3968
$\mathring{\mathrm{A}}$ are among the most prominent absorption features
in FGK stars, serving as the basis for narrow-band metallicity surveys
like the Pristine Survey \citep{starkenburg+17}. Studies of extremely
metal-poor stars find [Ca/Fe] $= 0.50 \pm 0.09$ in the early Galaxy
\citep{spite+12}, while field star studies at higher metallicities find
[Ca/Fe] ranging from $-0.15$ to $+0.5$ dex \citep{yang+22}.
We adopted [Ca/Fe] = $-0.5$ to $+0.5$ dex, with the range extending
slightly below typical field star values to encompass potential Ca-poor
populations and reaching the upper $\alpha$-enhancement observed in old
systems.

\section{Robustness of the colour selection}\label{sec-appendix-robustness}

The colour rankings reported in this work are derived from a discrete grid of
model atmospheres. This appendix examines whether those rankings are properties
of the underlying physics or artefacts of how the grid samples parameter space.
The geometry of the grid, which sets the scope of these tests, is described in
Appendix~\ref{sec-appendix-grid}.

Two tests are applied. In \emph{resampling}, the ranking is recomputed on random
subsets retaining 90\% and 80\% of the models (100 replicates each). In
\emph{leave-one-node-out}, one entire lattice node is deleted --- e.g.\ every
model at $T_\mathrm{eff} = 6000$\,K --- and the ranking recomputed; this is the
closest surrogate for a denser grid. Since $R^2$ is obtained from a regression
fitted to the data supplied, both tests
measure the stability of the estimate under changes to the grid; they are not
out-of-sample cross-validation.

Leave-one-node-out is applied along the $T_\mathrm{eff}$ (22 nodes) and
$\mathrm{[Fe/H]}$ (7 nodes) axes. It is not applied to $\log g$, where deleting
one of only five levels removes an entire evolutionary regime, nor to the
elemental abundances, where only two or three levels are available. Stability
with respect to these axes is assessed by resampling alone.

Under resampling, J0660-J0910 is recovered as the leading colour for
$\log_{10}(T_\mathrm{eff})$ in 100/100 replicates at 90\% retention ({91} at
80\%), and J0460-J0510 for $\log g$ in {94}/100 ({87} at 80\%). For
$\mathrm{[Fe/H]}$, J0490-J0520 is recovered in {95}/100 replicates ({96} at 80\%);
when displaced, the replacement is
{J0840-J0850 or J0390-J0400 (both Ca\,\textsc{ii}), other established metallicity indicators.} The stability of a ranking tracks the $R^2$
gap between the leading colour and its closest competitor relative to the
replicate-to-replicate scatter, not the magnitude of $R^2$ itself.

{Under leave-one-node-out, J0660-J0910 or an adjacent colour pairing J0640--J0660 with J0820--J0910 ($R^2$ within $10^{-4}$) leads for
$\log_{10}(T_\mathrm{eff})$ after every $T_\mathrm{eff}$ and $\mathrm{[Fe/H]}$ node removal; J0660-J0910 itself remains first in 15 of the 29.
J0460-J0510 for $\log g$ survives 19/22 and 4/7.}
For $\mathrm{[Fe/H]}$ the ranking survives 20/22 $T_\mathrm{eff}$ removals but
fails when the 4\,000\,K or 5\,000\,K nodes are deleted (the colour drops to {11th} and
{4th}, respectively), revealing a dependence on the cool-star regime rather than on
sample size: removing the 405 models at 4\,000\,K displaces it far more than
removing {427} models at random. Removing a $\mathrm{[Fe/H]}$ node truncates the
range of the quantity being predicted; J0490-J0520 remains first for {four} of
the seven nodes and within the top five for all of them. When one of the three
most metal-rich nodes is removed, the lead passes to {J0390-J0400 (Ca\,\textsc{ii} H\&K, $R^2 \sim 0.08$--$0.11$)}; the
single-colour ranking is loosely held because several colours carry comparable
metallicity information, reinforcing the multivariate conclusion of
Sect.~\ref{sec-atmpars}.

The final column of Table~\ref{tbl-r2-metric} reports, for each element, the
fraction of resampling replicates in which the first-ranked colour is recovered,
at 90\% retention.
{Calcium and oxygen retain their leading colour in every
replicate (also at 80\% retention); magnesium in 90\%, nitrogen in 88\%,
sodium in 53\%, carbon in 52\% and helium in 52\%.}

These frequencies track the $R^2$ separation between the leading colours
relative to the replicate-to-replicate scatter, as they did for the atmospheric
parameters. Calcium, whose first and second colours differ by
$\Delta R^2 =$ {0.030}, about six times the scatter, is recovered without
exception; sodium, whose first two differ by $0.0004$, well within the scatter,
is recovered in only about half of the replicates, the remainder being shared
between two competing colours. A low frequency should therefore be read as a statement that several
colours carry comparable information about that element --- not that the element
produces no photometric signal. Detectability is quantified separately, by
$\Delta m_{AB}$ in Sect.~\ref{sec-general-metallicity-regime}, and orders the
elements differently: carbon has the largest photometric signal of any element
in our grid {while being recovered in only 52\% of replicates, because its two leading colours
(J0770-J0790 and J0780-J0790, over the same CN band) are nearly tied: $\Delta R^2 = 0.002$,
about half the replicate-to-replicate scatter.}

Neither test can detect structure on scales finer than the node spacing (1000\,K in $T_\mathrm{eff}$ below 15\,000\,K, coarser above). Excluding such structure would require a denser grid in a restricted regime. The tests indicate where this would be most informative: the cool end of the grid, where removing a single node changes the leading colour for $\log g$ and $\mathrm{[Fe/H]}$.

\section{Simulation of typical observational
errors}\label{sec-errors}

We simulated typical observational error by generating bootstrapped stars based on our models and the currently available photometric data from the mini-JPAS survey, as detailed below.
The bootstrapped stars were calculated considering the set of 1596
J-PAS colors from the synthetic stars (models). To simulate observed
stars, we adopted the photometric data from the set of observed stars
from mini-JPAS \citep{Yuan23}. Among the available set of 2,895 observed
stars, we considered only those with photometry available in all 57
J-PAS bands: 1828 stars.
For each simulated star, we bootstrapped all colors based on a Gaussian
distribution, aiming at having color values centered at those from the
models with a variance according to the observations. Each Gaussian
distribution was generated with the mean at the model values and
considering a standard deviation ($\sigma$) equal to the median absolute
deviation (MAD) value obtained from mini-JPAS observed colors. To mimic
the errors, we also added a Gaussian noise with a distribution centered
on the typical photometric errors found in the mini-JPAS sample, where we
adopted the median error value as the Gaussian mean, and with a defined
$\sigma$ of the MAD value of observed errors. Finally, a set of 100
bootstrapped stars were created for each synthetic star. The
typical errors (16th to 84th percentile range) vary from 0.030 to 0.095
mag with a median value of 0.041 mag.
The observed sample from mini-JPAS is
limited in terms of $T_\mathrm{eff}$ and $\log g$, so our simulated
observational errors may have a bias towards late-type main-sequence stars.
The uncertainties simulated here serve only to display typical
photometric errors in Figs.~\ref{fig-feature-selection} and~\ref{fig-placco22-plane};
they play no role in the detectability threshold of
Sect.~\ref{sec-general-metallicity-regime}.

\end{appendix}
\end{document}